\documentclass[a4paper,11pt]{article}
\usepackage{jheppub}
\usepackage{adjustbox}

\title{Rotational Thermodynamics in the Joint Large-Radius Limit: Finite-Size Constraints on Perturbative Confinement}

\author[a]{Lei Zhang}
\author[b]{Mei Huang}
\affiliation[a]{School of Physical Sciences, University of Chinese Academy of Sciences, Beijing 101408, China}
\affiliation[b]{School of Nuclear Science and Technology, University of Chinese Academy of Sciences, Beijing 101408, China}
                 
\emailAdd{zhanglei231@mails.ucas.ac.cn}   
\emailAdd{huangmei@ucas.ac.cn}            

\abstract{Rotation requires a finite spatial extent constrained by causality, raising the question of how a large-system limit can retain a finite rotational response. Starting from a free scalar field in a cylinder with a homogeneous Dirichlet condition on its Bessel radial factor, we study the joint large-radius and slow-rotation limit, \(R\to\infty\) and \(\omega\to0\) at fixed \(\nu=\omega R\). Local quantities are evaluated at fixed \(x=\rho/R<1\). We derive the continuous mode-density measure \(\zeta(\epsilon)=\sqrt{1-\epsilon^2}/\pi\)\footnote{Throughout this paper, $\zeta(\epsilon)$ denotes the mode-density measure of the Bessel-zero spectrum, Eq.~\eqref{eq:bc-040}; it is unrelated to the Riemann zeta function.} and establish consistency between the spatial average of the local thermodynamic potential and the global spectral sum. This construction recovers the usual local expression in an unbounded Bessel basis while retaining the scaling relation required for its real-rotation interpretation. Applying this framework to the one-loop Polyakov-loop potential of Yang–Mills theory under imaginary rotation, we find that the spin-rotation shift vanishes in the joint limit at fixed \(\nu_I=\Omega_I R\), whereas orbital rotation survives as a positive, background-independent factor multiplying the nonrotating potential. The minimizing background therefore remains unchanged, and the perturbative confinement mechanism does not survive this limit. Upon analytic continuation to real rotation, this multiplicative factor acquires a natural thermodynamic interpretation through the Tolman–Ehrenfest effect.  At finite size, positivity and angular comparison of the disk Dirichlet heat kernel yield necessary conditions for a center-symmetric absolute minimum of the local potential under the adopted boundary conditions: \(|\widetilde\Omega_I|\geq\pi/2\) for \(\mathrm{SU}(2)\) and \(|\widetilde\Omega_I|>\pi/3\) for \(\mathrm{SU}(3)\). Within \(|\nu_I|<1\), these require \(RT<2/\pi\) and \(RT<3/\pi\), respectively. These bounds are incompatible with the scale separation \(RT\gg1\) required for a macroscopic four-dimensional thermal system, limiting the applicability of this one-loop mechanism to the macroscopic rotating Yang--Mills phase diagram.}


\begin{document}
\maketitle
\section{Introduction}

Over the past decade, observations of spin polarization in heavy-ion collisions have renewed interest in rotating quantum many-body systems. In noncentral relativistic heavy-ion collisions, part of the orbital angular momentum of the incident nuclei can be transferred to the produced matter, generating strong vortical motion in the quark--gluon plasma (QGP). The STAR Collaboration at the Relativistic Heavy Ion Collider (RHIC) at Brookhaven National Laboratory measured global hyperon spin polarization through the angular distributions of weak-decay products, providing experimental evidence of strong vorticity in the collision medium \cite{STAR:2017ckg,Fukushima:2018grm,Becattini:2020ngo,Huang:2020dtn}. Related polarization measurements indicate that the vorticity can reach values of order $10^{22}\,\mathrm{s}^{-1}$.

These experimental developments have made rotation an important topic in the study of strongly interacting matter under extreme conditions. Alongside temperature, chemical potential, and magnetic field, angular velocity is an external parameter that influences the thermodynamic properties of the system. Rotational effects have been studied for scalar fields \cite{Duffy:2002ss,Guo:2021gbz,Siri:2024scq,Salvio:2025rma,Bai:2025rwx,Gecic:2026iry,Hernandez:2026lyd,Castano-Yepes:2026qqs,Ambrus:2023bid}, fermion fields \cite{Iyer:1982ah,Vilenkin:1980zv,Ambrus:2014uqa,Ambrus:2015lfr,Ayala:2021osy,Salvio:2025ggj,Patuleanu:2026cox}, and vector and gauge fields \cite{Chernodub:2018era,Xu:2021kjg,Salvio:2026ewl,Ayala:2026ixw,Garcia-Contreras:2026vjm}. A central question is how rotation affects the QCD phase structure: whether it promotes or suppresses chiral symmetry restoration \cite{Chen:2015hfc,Jiang:2016wvv,Ebihara:2016fwa,Chernodub:2016kxh,Chernodub:2017ref,Zhang:2020hha,Morales-Tejera:2025qvh,Sadooghi:2021upd,Mehr:2022tfq,Chen:2023cjt,Singha:2024tpo,Wang:2018sur,Chen:2022mhf,Gaspar:2023nqk,Sun:2023yux,TabatabaeeMehr:2023tpt,Hernandez:2024nev,Sun:2023kuu,Sun:2024anu,Xiao:2026dzb,Chen:2024jet,Wang:2019nhd,Wang:2018zrn,Singha:2025zvh} and deconfinement \cite{Fujimoto:2021xix,Chen:2020ath,Chernodub:2020qah,Jiang:2023zzu,Jiang:2024zsw,Sun:2023kuu,
Singha:2024tpo,Singha:2025zvh,Chen:2024jet,Li:2026pkd,Du:2026hcr,Mameda:2023sst,Cao:2023olg,Braguta:2023tqz,
Chen:2022smf,Chen:2026ced,Zhang:2026ctc,Wang:2025mmv,Fukushima:2025hmh}, and how it modifies the corresponding critical temperatures and the nature of the transitions.

Direct lattice simulations of real rotation face additional technical difficulties. A real angular velocity generally introduces complex terms into the Euclidean action, producing a rotation-induced sign problem even in pure gluodynamics. One approach is to introduce an imaginary angular velocity, $\omega=i\Omega_I$, perform simulations under imaginary rotation, and then analytically continue the results to real angular velocity within the appropriate domain of analyticity and parameter range. Lattice simulations at imaginary angular velocity have investigated rotating gluodynamics, including its thermodynamics, confinement--deconfinement transition, and spatially inhomogeneous phases \cite{Braguta:2020biu,Braguta:2021jgn,Chernodub:2022veq,Braguta:2023iyx,Braguta:2024zpi,Ding:2026gtv}; lattice studies have also examined rotating QCD matter with dynamical quarks \cite{Yang:2023vsw}.

Lattice calculations and effective models have yet to produce a fully consistent physical picture. In particular, many effective models predict a dependence of the deconfinement critical temperature on rotation that differs qualitatively from the results of several lattice studies, although some calculations find qualitative agreement with the lattice \cite{Sun:2024anu,Mameda:2023sst,Cao:2023olg,Li:2026pkd,Du:2026hcr}. The influence of rotation on the QCD transition therefore remains an open question. Establishing a unified picture requires comparing different methods under compatible theoretical assumptions, rotation parameters, and spatial boundary conditions.

In QCD effective models with a quasi-free quadratic fluctuation operator around a homogeneous mean-field background, such as the Nambu--Jona-Lasinio (NJL) model and the quark--meson linear sigma model (LSM$q$), the mean field enters the single-particle spectrum primarily through parameters such as the effective mass. Rigid rotation modifies the thermal distribution through $H-\omega J_z$, acting as a mode-dependent effective chemical potential for a mode of definite angular momentum. For a scalar Bose field, this effective chemical potential is $\mu_{\mathrm{eff}}=\omega l$. If the unbounded-space spectrum is used directly at fixed nonzero real angular velocity, causality cannot be maintained throughout space, and modes with $E_k-\omega l\le0$ may occur. The Bose thermal distribution and partition function then cease to be well defined. 
A rigidly rotating system in thermal equilibrium must therefore have
a restricted spatial extent and appropriate boundary conditions.
Boundary effects have been studied for rotating quantum fields
\cite{Nicolaevici:2001yy,Duffy:2002ss,Ambrus:2015lfr},
interacting fermionic matter and chiral models
\cite{Ebihara:2016fwa,Chernodub:2016kxh,Chernodub:2017ref,
Zhang:2020hha,Morales-Tejera:2025qvh,Sadooghi:2021upd,
Mehr:2022tfq,Chen:2023cjt,Singha:2024tpo},
and scalar systems
\cite{Castano-Yepes:2026qqs}.

For a cylinder of radius $R$, the condition $|\omega|R<1$ keeps the entire system inside the light cylinder. In a bounded system, the boundary conditions may also need to be compatible with the field dynamics and the relevant conservation laws. For rotating fermions, for example, Hermiticity of the Hamiltonian with respect to the Dirac inner product requires the boundary bilinear form generated by integration by parts to vanish; this motivates spectral or MIT bag boundary conditions \cite{Ambrus:2015lfr}. For a $U(1)$ gauge field, requiring vanishing boundary fluxes of energy, axial momentum, and axial angular momentum leads to ideal-conductor or ideal-magnetic-conductor boundary conditions. The radial functions of the different physical modes then obey Dirichlet or Neumann conditions, respectively \cite{Chernodub:2018era}. A simple prescription is to impose a homogeneous Dirichlet condition on the Bessel radial factor, $J_l(k_\perp R)=0$. The radial momentum is then discrete, $k_{\perp,lm}=j_{l,m}/R$, where $j_{l,m}$ is the $m$-th positive zero of the Bessel function of the first kind $J_l$. Physically, the boundary introduces an angular-momentum-dependent infrared lower bound on the radial momentum, excluding the long-wavelength modes of the unbounded spectrum that could make the rotating-frame energy nonpositive \cite{Fujimoto:2021xix,Jiang:2023zzu,Jiang:2024zsw,Chen:2022smf,Salvio:2025rma,Salvio:2025ggj,Salvio:2026ewl}. Since $j_{|l|,1}>|l|$, we have
\begin{equation}
k_{\perp,l1}
 =\frac{j_{|l|,1}}R
> \frac{|l|}R
> |\omega l|
 =|\mu_{\mathrm{eff}}|.
\label{eq:bc-001}
\end{equation}
Consequently, for Bose modes with nonnegative effective mass squared and no additional destabilizing real chemical potential, every radial level satisfies $E_k-\omega l>0$, avoiding these rotation-induced pathologies. This prescription also introduces a discrete Bessel-zero spectrum and finite-size effects, making practical calculations more demanding.

By contrast, imaginary rotation acts as an imaginary effective chemical potential and enters the thermal weight as a phase, so it does not generate the same pathologies. Some studies therefore omit an explicit spatial boundary and treat imaginary angular velocity as a freely adjustable parameter when investigating the QCD response. A particularly interesting result is the one-loop perturbative confinement phase induced by imaginary rotation \cite{Chen:2022smf,Chen:2026ced,Zhang:2026ctc}. Nevertheless, a mathematically well-defined imaginary-rotation partition function does not remove the pathologies of real rotation, and its predictions cannot be directly assigned a real-rotation interpretation by analytic continuation.

Imaginary rotation was introduced to circumvent the sign problem in lattice simulations of real rotation and to extract real-rotation information through analytic continuation. For this purpose, the finite geometry, boundary conditions, and causality constraint of real rotation remain relevant after replacing the angular velocity by an imaginary one; actual lattice calculations strictly respect this constraint \cite{Braguta:2020biu,Braguta:2021jgn,Chernodub:2022veq,Braguta:2023iyx,Braguta:2024zpi,Ding:2026gtv}. It remains unclear whether the novel predictions of Ref.~\cite{Chen:2022smf}, obtained without an explicit boundary treatment, can be verified on the lattice within the causality-compatible range of imaginary angular velocity. This question is particularly relevant to the proposed adiabatic-continuity path connecting the conventional confined phase to the perturbative confinement phase.

In a bounded rotating system, boundary conditions modify the single-particle spectrum and introduce finite-size effects in addition to restricting the spatial extent. When studying the spatially inhomogeneous response to rotation, one must account for the fact that the boundary itself produces radial dependence in local quantities, such as the condensate, even without rotation. To separate these effects, numerical calculations usually employ a large system and first verify that interior quantities in the nonrotating case approach the infinite-volume results at the same temperature. For example, Refs.~\cite{Ebihara:2016fwa,Wang:2018zrn} use a radius $R=30M_0^{-1}$ in the NJL model, where $M_0$ is the vacuum mass scale defined there, and check the interior condensate profile and its temperature dependence to establish that finite-size corrections in the region of interest are sufficiently small.

As $R$ increases, however, the radial momentum spectrum becomes denser. More radial zeros and angular-momentum modes are then needed to cover the same physical momentum range at the same accuracy, increasing the numerical cost of the spectral sum. Pronounced boundary effects may also persist near the boundary, where physical quantities exhibit oscillatory behavior~\cite{Ebihara:2016fwa,Wang:2018zrn}.

These requirements must be reconciled: a finite boundary is needed to maintain causality and a well-defined partition function for rigid real rotation, while boundary-induced finite-size corrections must be controlled to identify the rotational response. We therefore start from a bounded system and study rotation analytically in the joint large-radius and slow-rotation limit at fixed temperature,
\begin{equation}
R\to\infty,\qquad \omega\to0,\qquad \omega R=\nu,\qquad |\nu|<1
\label{eq:bc-002}
\end{equation}
We refer to this scaling as \emph{the joint limit} throughout the paper. For local quantities, we also keep $x=\rho/R\in[0,1)$ fixed. At any fixed $x<1$, the distance to the boundary, $R-\rho=R(1-x)$, diverges as $R$ increases, while the local rotation parameter $\omega\rho=\nu x$ can remain finite. This retains a nontrivial rotational response while keeping the observation point far from the boundary. The joint-limit expressions are not merely formal infinite-radius results: they provide analytic representatives of finite-radius calculations once the system has entered the regime where the observables of interest are insensitive to finite-size effects. For rotating systems, this gives a continuum benchmark—and, in that regime, an alternative to explicit summation over the discrete radial spectrum—while retaining the causality-compatible scaling between angular velocity and system size. Continuum expressions in the joint limit are particularly useful for loop calculations of the rotation dependence of masses and coupling constants, because interaction vertices often contain integrals of several Bessel functions. Determining these dependences may be essential to achieving qualitative agreement between models and lattice results \cite{Jiang:2023zzu,Jiang:2024zsw,Du:2026hcr}.

Using a free scalar Bose field, we study the global and local thermodynamic potentials in this joint limit as an analytically tractable example of quasi-free fluctuations around a mean-field background. Previous work \cite{Salvio:2025rma} introduced a $\zeta$ measure for the continuous radial momentum spectrum through a numerical analysis of Bessel-zero spacings at large angular momentum and used it to construct the global thermodynamic potential. Here we derive this measure analytically, obtain the corresponding local potential, and establish the consistency of the two descriptions by comparing the spatial average of the local potential with the global spectral sum.

In taking the continuum limit of the local spectrum, we recover the thermodynamic potential usually derived directly in an unbounded Bessel basis from a finite system with boundary conditions as $R\to\infty$. This agreement shows that \textbf{the absence of an explicit boundary condition does not detach the local expression from the physical setting of a bounded system; using an unbounded basis does not, by itself, remove the boundary and causality constraints on its real-rotation interpretation.} The joint limit further relates the local continuous spectrum to the global $\zeta$-measure description, making clear that the scaling relation between angular velocity and system size remains essential to their physical applicability.

The method extends to effective models with a quasi-free quadratic fluctuation operator around a mean-field background that admit the corresponding cylindrical mode expansion. Examples include the relevant mean-field calculations in the NJL and LSM$q$ models, where the background enters the single-particle spectrum through parameters such as the effective mass, while the classical potential contributes separately. As an application, we examine one-loop perturbative confinement under imaginary rotation. This mechanism involves a finite $\beta\Omega_I$, whereas $\beta\Omega_I\to0$ in the joint limit at fixed temperature and fixed $\Omega_I R$. We distinguish the spin-rotation and orbital-rotation contributions to determine whether the mechanism survives this limit.

The paper is organized as follows. Section~\ref{sec:theory} starts from the discrete scalar modes in a finite cylinder with homogeneous Dirichlet boundary conditions, constructs their summation spectrum and thermodynamic potential, derives the $\zeta$ measure analytically, and establishes the consistency of the local and global descriptions in the joint limit. Section~\ref{sec:application} applies this framework to the one-loop Polyakov-loop effective potential of Yang--Mills theory under imaginary rotation. It distinguishes the spin-rotation and orbital-rotation contributions, analyzes the joint limit and its continuation to real rotation, and derives necessary conditions for finite-size perturbative confinement, illustrated by on-axis numerical results for $\mathrm{SU}(2)$ and $\mathrm{SU}(3)$. Section~\ref{sec:summary} summarizes the results and discusses future directions. Appendices~\ref{A} and~\ref{B} contain the asymptotic analyses of the Bessel-zero spectrum and normalization factor, respectively. Appendices~\ref{C} and~\ref{D} evaluate the local and global momentum integrals, while Appendices~\ref{E}--\ref{G} present the heat-kernel proofs of positivity and the potential comparisons.

\section{Thermodynamic potential of a bounded rotating scalar field and its continuum limit}
\label{sec:theory}
A field theory with a quasi-free quadratic fluctuation operator has an action of the form
\begin{equation}
S_E\propto\int_D d^4x \langle\phi |x\rangle \hat{D}(x)\langle x |\phi \rangle=\langle\phi | \hat{D}|\phi \rangle
\label{eq:bc-003}
\end{equation}
The partition function and related physical quantities involve $\operatorname{Tr}\ln\hat D$. The eigenstates $|q\rangle$ and eigenvalues $\lambda(q)$ of $\hat D$ satisfy
\begin{equation}
\hat{D}|q \rangle=\lambda(q)|q \rangle
\label{eq:bc-004}
\end{equation}
The eigenstates need not be normalized to unity, since physical results are independent of their normalization. Let $\sum_q$ collectively denote the discrete sums, continuous integrals, and weights associated with these states. Completeness then reads
\begin{equation}
\sum_q|q\rangle\langle q|=\hat 1.
\label{eq:bc-005}
\end{equation}
We call this sum-integral measure $\sum_q$ the \textbf{summation spectrum}. The trace becomes
\begin{equation}
\operatorname{Tr} \ln \hat{D}=\sum_{q}\langle q|\ln \hat{D}|q\rangle =\sum_{q}\langle q|q\rangle \ln \lambda(q)
\label{eq:bc-006}
\end{equation}
To distinguish mode counting in the trace from the summation spectrum in the completeness relation, we define
\begin{equation}
\widehat{\sum}_q F(q)
\equiv
\sum_q\langle q|q\rangle F(q),
\label{eq:bc-007}
\end{equation}
We call $\widehat{\sum}_q$ the \textbf{pure summation spectrum}. It includes the state norm $\langle q|q\rangle$ and counts individual modes in the operator trace; \textbf{it is independent of the eigenstate normalization convention}. For a stationary background, the time dependence is usually straightforward, and temporal and spatial modes can be separated:
\begin{equation}
| q\rangle=|\tilde{q}\rangle \otimes |n\rangle \qquad \langle \tau |n\rangle=e^{-i\omega_n \tau}
\label{eq:bc-008}
\end{equation}
Here $\tilde q$ denotes the spatial quantum numbers, and $\omega_n$ is the Matsubara frequency appropriate to the field statistics. The trace then involves
\begin{equation}
\sum_{\tilde q}\langle \tilde q| \tilde q\rangle \sum_{\omega_n}\ln \lambda(\omega_n,\tilde q)=\int _D d^3\vec{x}\sum_{\tilde q}\langle \tilde q|\vec{x}
\rangle\langle\vec{x}|\tilde q\rangle \sum_{\omega_n}\ln \lambda(\omega_n,\tilde q)
\label{eq:bc-009}
\end{equation}
The left-hand side counts modes globally, while the right-hand side expresses the same trace in terms of local mode weights. These yield the global and local thermodynamic potentials, respectively. The Matsubara sum $\sum_{\omega_n}\ln\lambda(\omega_n,\tilde q)$ is standard; the main task is to determine the summation spectrum $\sum_{\tilde q}$ and the pure summation spectrum $\widehat\sum_{\tilde q}=\sum_{\tilde q}\langle\tilde q|\tilde q\rangle$. The former follows directly from eigenstate orthogonality. For an arbitrary state $|\psi\rangle$, completeness gives
\begin{equation}
\langle \tilde q|\psi\rangle
=
\sum_{\tilde q'}\langle \tilde q|\tilde q'\rangle\langle \tilde q'|\psi\rangle.
\label{eq:bc-010}
\end{equation}
Orthogonality leaves only the matching mode, so
\begin{equation}
\langle \tilde q|\psi\rangle
=
\langle \tilde q|\psi\rangle
\sum_{\tilde q'}\langle \tilde q|\tilde q'\rangle.
\label{eq:bc-011}
\end{equation}
The summation measure therefore satisfies
\begin{equation}
\sum_{\tilde q'}\langle \tilde q|\tilde q'\rangle=1.
\label{eq:bc-012}
\end{equation}
Here $\tilde q$ includes all quantum numbers needed to specify a mode. Substituting the explicit orthogonality relation determines the summation spectrum without constructing the coordinate-space completeness kernel.

\subsection{Discrete modes in a finite cylinder and the thermodynamic potential}

We illustrate the construction with a free real scalar field, deriving its summation spectrum, pure summation spectrum, and thermodynamic potential in a finite cylinder. The Lagrangian is
\begin{equation}
\mathcal L
=
\frac12\partial_\mu\phi\,\partial^\mu\phi
-\frac12\mu^2\phi^2,
\label{eq:bc-013}
\end{equation}
Consider a cylinder of radius $R$ and transverse area $A_\perp=\pi R^2$, rotating rigidly about the $z$ axis with real angular velocity $\omega$. Axial momentum is continuous. We use an axial length $H$ for volume normalization, so that $V=A_\perp H$.

In the rotating frame, rotation modifies the time derivative in the quadratic operator. With $\hat L_z=-i\partial_\theta$, the Euclidean operator is
\begin{equation}
\hat D_E(\omega)
=
-\bigl(\partial_\tau-\omega\hat L_z\bigr)^2
-\nabla^2+\mu^2.
\label{eq:bc-014}
\end{equation}
To satisfy causality for real rotation, we require $|\omega|R<1$ and impose the homogeneous Dirichlet boundary condition
\begin{equation}
\phi(\tau,R,\theta,z)=0.
\label{eq:bc-015}
\end{equation}
We choose spatial eigenstates of the form
\begin{equation}
|\widetilde q\rangle=|k_{\perp,lm},l,k_z\rangle,
\qquad
\langle\rho,\theta,z|k_{\perp,lm},l,k_z\rangle
=
J_l(k_{\perp,lm}\rho)e^{il\theta-ik_zz}.
\label{eq:bc-016}
\end{equation}
The boundary condition fixes the discrete radial momenta,
\begin{equation}
k_{\perp,lm}=\frac{j_{l,m}}R,
\qquad
l\in\mathbb Z,\quad m=1,2,\ldots,
\label{eq:bc-017}
\end{equation}
where $j_{l,m}$ is the $m$-th positive zero of $J_l$, with $j_{-l,m}=j_{l,m}$ for integer order. Bosonic periodicity in Euclidean time gives $\omega_n=2\pi nT$, and hence
\begin{equation}
\hat D_E|n,\widetilde q\rangle
=
\lambda(\omega_n,\widetilde q)|n,\widetilde q\rangle,
\label{eq:bc-018}
\end{equation}
with
\begin{equation}
\lambda(\omega_n,\widetilde q)
=
(\omega_n-i\omega l)^2+E_{lm}^2(k_z),
\qquad
E_{lm}(k_z)
=
\sqrt{k_{\perp,lm}^{\,2}+k_z^2+\mu^2}.
\label{eq:bc-019}
\end{equation}
The orthogonality relation of the spatial eigenstates is
\begin{equation}
\langle k_{\perp,l'm'},l',k_z'
|k_{\perp,lm},l,k_z\rangle =
(2\pi)^2N_{l,m}\,
\delta_{ll'}\delta_{mm'}\delta(k_z-k_z'),
\label{eq:bc-020}
\end{equation}
with
\begin{equation}
N_{l,m}
=
\int_0^R\rho\,d\rho\,J_l^2(k_{\perp,lm}\rho)
=
\frac{R^2}{2}J_{l+1}^2(j_{l,m}).
\label{eq:finite-radial-normalization}
\end{equation}
Equation~\eqref{eq:bc-012} then determines the summation spectrum:
\begin{equation}
\sum_{k_\perp,l,k_z}
=
\sum_{l,m}\int_{-\infty}^{\infty}
\frac{dk_z}{(2\pi)^2N_{l,m}}.
\label{eq:bc-021}
\end{equation}
The state norm is
\begin{equation}
\langle k_{\perp,lm},l,k_z
|k_{\perp,lm},l,k_z\rangle
=
2\pi HN_{l,m},
\label{eq:bc-022}
\end{equation}
and the resulting pure summation spectrum is
\begin{equation}
\widehat{\sum}_{k_\perp,l,k_z}
=
\sum_{k_\perp,l,k_z}
\langle k_{\perp,lm},l,k_z
|k_{\perp,lm},l,k_z\rangle
=
H\sum_{l,m}\int_{-\infty}^{\infty}\frac{dk_z}{2\pi}.
\label{eq:bc-023}
\end{equation}
Expressing the state norm as a spatial integral gives a local representation of the same pure summation spectrum:
\begin{equation}
\begin{aligned}
\widehat{\sum}_{k_\perp,l,k_z}
&=
\int_Dd^3\vec{x}\,
\sum_{k_\perp,l,k_z}
\langle k_{\perp,lm},l,k_z|\vec{x}\rangle
\langle \vec{x}|k_{\perp,lm},l,k_z\rangle\\
&=
2\pi H\int_0^R\rho\,d\rho
\sum_{l,m}\int_{-\infty}^{\infty}
\frac{dk_z}{(2\pi)^2N_{l,m}}\,
J_l^2(k_{\perp,lm}\rho).
\end{aligned}
\label{eq:bc-024}
\end{equation}
The free-field partition function is
\begin{equation}
Z_0
=
\int\mathcal D[|\phi\rangle]\,
\exp\!\left(-\frac12\langle\phi|\hat D_E|\phi\rangle\right)
\propto
(\det\hat D_E)^{-1/2}.
\label{eq:bc-025}
\end{equation}
Hence the thermodynamic potential density is
\begin{equation}
\widetilde\Omega_{\rm glob}
=
-\frac{T}{V}\ln Z_0
=
\frac{T}{2V} \ln \det \hat D_E
=
\frac{T}{2V}
\widehat{\sum}_{\widetilde q}
\sum_{\omega_n}\ln\lambda(\omega_n,\widetilde q).
\label{eq:bc-026}
\end{equation}
Substituting the global representation of the pure summation spectrum yields
\begin{equation}
\widetilde\Omega_{\rm glob}
=
\frac{T}{2A_\perp}
\sum_{l,m}\int\frac{dk_z}{2\pi}
\sum_{\omega_n}
\ln\!\left[
(\omega_n-i\omega l)^2+E_{lm}^2(k_z)
\right].
\label{eq:bc-027}
\end{equation}
Performing the Matsubara sum and using the symmetry $l\leftrightarrow-l$, we obtain
\begin{equation}
\widetilde\Omega_{\rm glob}
=
\frac1{A_\perp}
\sum_{l,m}\int\frac{dk_z}{2\pi}
\left[
\frac{E_{lm}}2
+
T\ln\!\left(
1-e^{-\beta(E_{lm}-\omega l)}
\right)
\right].
\label{eq:bc-028}
\end{equation}
Using the local representation instead expresses the thermodynamic potential density as a spatial average,
\begin{equation}
\widetilde\Omega_{\rm glob}
=
\frac1V\int_Dd^3 \vec{x}\,\widetilde\Omega_{\rm loc}(\vec{x}),
\label{eq:bc-029}
\end{equation}
where cylindrical symmetry gives
\begin{equation}
\widetilde\Omega_{\rm loc}(\rho)
=
\sum_{l,m}\int
\frac{dk_z}{(2\pi)^2N_{l,m}}\,
J_l^2(k_{\perp,lm}\rho)
\left[
\frac{E_{lm}}2
+
T\ln\!\left(
1-e^{-\beta(E_{lm}-\omega l)}
\right)
\right].
\label{eq:bc-030}
\end{equation}
Both expressions follow from the same pure summation spectrum, and their zero-point terms must be treated with compatible regularizations. For imaginary rotation, $\omega=i\Omega_I$, the thermal contributions of positive and negative angular-momentum modes are complex conjugates, so the thermal logarithm can be written explicitly as its real part. In mean-field models with the corresponding quadratic fluctuation structure, statistics, internal degrees of freedom, and effective masses modify the eigenvalues and thermal weights. The construction of the summation spectrum and pure summation spectrum nevertheless proceeds in the same way.

\subsection{The \texorpdfstring{$\zeta$}{zeta} measure and the global thermodynamic potential in the joint limit}

As $R\to\infty$, the radial momentum spectrum becomes continuous. To retain angular-momentum modes that grow with system size, we introduce
\begin{equation}
y\equiv\frac lR.
\label{eq:bc-031}
\end{equation}
Adjacent angular-momentum modes are separated by $\Delta y=1/R$, so $y$ becomes continuous in this limit. We examine the radial zero spacing at fixed $l$ and at fixed nonzero $y$ in turn.

At fixed $l$, the first zero $j_{l,1}$ is finite, and the lowest radial momentum $j_{l,1}/R$ tends to zero. For finite nonzero $k_\perp$, the corresponding zeros satisfy $j_{l,m}=Rk_\perp\to\infty$, requiring $m\to\infty$. The McMahon asymptotic expansion gives
\begin{equation}
j_{l,m}
=
\left(m+\frac{|l|}{2}-\frac14\right)\pi
+O(m^{-1}),
\label{eq:bc-032}
\end{equation}
and therefore
\begin{equation}
\Delta j_{l,m}
\equiv j_{l,m+1}-j_{l,m}\to\pi,
\qquad
R\,\Delta k_{\perp,lm}\to\pi.
\label{eq:bc-033}
\end{equation}
Thus the radial momenta become equally spaced at fixed $l$.

At fixed nonzero $y$, $|l|=R|y|\to\infty$. The first zero has the large-order asymptotic form
\begin{equation}
j_{l,1}
=
|l|+\alpha_1|l|^{1/3}
+O(|l|^{-1/3}),
\qquad
\alpha_1\simeq1.855757,
\label{eq:bc-034}
\end{equation}
which implies
\begin{equation}
k_{\perp,l1}=\frac{j_{l,1}}R\to|y|.
\label{eq:bc-035}
\end{equation}
The continuous radial spectrum therefore has lower bound $|y|$. For a fixed low radial index $m$, the spacing between adjacent zeros grows as $\Delta j_{l,m}\propto|l|^{1/3}\to+\infty$, whereas the momentum spacing still vanishes:
\begin{equation}
\Delta k_{\perp,lm}
=\frac{\Delta j_{l,m}}R
\propto R^{-2/3}\to0.
\label{eq:bc-036}
\end{equation}
As the radial index increases, $k_\perp$ moves a finite distance above $|y|$, and the zeros leave the region $j\simeq|l|$. For $j_{l,m}\gg|l|$, the zero spacing approaches $\pi$. Thus $\Delta j_{l,m}^{-1}$ ranges from $0$ to $1/\pi$, and the continuous radial spectrum has a nonuniform mode density.

Ref.~\cite{Salvio:2025rma} introduced the $\zeta$ measure numerically to describe this density. In the limit
\begin{equation}
|l|\to\infty,
\qquad
\frac{|l|}{j_{l,m}}\to\epsilon\in(0,1)
\label{eq:bc-037}
\end{equation}
the spacing depends on the ratio of angular momentum to zero position:
\begin{equation}
(\Delta j_{l,m})^{-1}
\simeq
\zeta\!\left(\frac{|l|}{j_{l,m}}\right).
\label{eq:bc-038}
\end{equation}
Since $j_{l,m}=Rk_{\perp,lm}$, the radial momentum density is
\begin{equation}
\frac1{\Delta k_{\perp,lm}}
\simeq
R\,\zeta\!\left(\frac{|y|}{k_{\perp,lm}}\right).
\label{eq:bc-039}
\end{equation}
Appendix~\ref{A} derives its analytic form from the large-order Bessel asymptotics:
\begin{equation}
\zeta(\epsilon)=\frac{\sqrt{1-\epsilon^2}}{\pi},
\qquad -1\leq\epsilon\leq1.
\label{eq:bc-040}
\end{equation}
We extend $\zeta$ evenly to negative arguments, with endpoint values
\begin{equation}
\zeta(0)=\frac1\pi,
\qquad
\zeta(\pm1)=0.
\label{eq:bc-041}
\end{equation}
Using $\Delta y=1/R$ and the radial mode density, we replace the discrete sum by
\begin{equation}
\sum_{l,m}\longrightarrow
\int_{-\infty}^{\infty}\frac{dy}{\Delta y}
\int_{|y|}^{\infty}\frac{dk_\perp}{\Delta k_\perp}
=
R^2\int_{-\infty}^{\infty}dy
\int_{|y|}^{\infty}dk_\perp\,
\zeta\!\left(\frac{|y|}{k_\perp}\right).
\label{eq:bc-042}
\end{equation}
Interchanging the integrals and setting $\epsilon=y/k_\perp$ gives
\begin{equation}
\sum_{l,m}
\longrightarrow
R^2\int_0^\infty k_\perp\,dk_\perp
\int_{-1}^{1}d\epsilon\,\zeta(\epsilon).
\label{eq:bc-043}
\end{equation}
Thus the pure summation spectrum of the preceding subsection becomes
\begin{equation}
\widehat{\sum}_{k_\perp,l,k_z}
\longrightarrow
HR^2\int_0^\infty k_\perp\,dk_\perp
\int_{-\infty}^{\infty}\frac{dk_z}{2\pi}
\int_{-1}^{1}d\epsilon\,\zeta(\epsilon).
\label{eq:bc-044}
\end{equation}

The continuum limit of the mode count does not itself involve angular velocity. To obtain the joint limit compatible with real-rotation causality, we keep $\nu=\omega R$ fixed with $|\nu|<1$. The rotational level shifts then remain finite:
\begin{equation}
\omega l
=
(\omega R)\frac lR
=
\nu y
=
\nu\epsilon k_\perp.
\label{eq:bc-045}
\end{equation}
Substituting this pure summation spectrum into the global thermodynamic potential gives
\begin{equation}
\widetilde\Omega_{\rm glob}
=
\frac1{2\pi^2}
\int_0^\infty k_\perp\,dk_\perp
\int_{-\infty}^{\infty}dk_z
\int_{-1}^{1}d\epsilon\,\zeta(\epsilon)
\left[
\frac{E_k}{2}
+
T\ln\!\left(
1-e^{-\beta(E_k-\nu\epsilon k_\perp)}
\right)
\right],
\label{eq:bc-046}
\end{equation}
where $E_k=\sqrt{k_\perp^2+k_z^2+\mu^2}$. Since $|\nu|<1$, every nonzero momentum mode satisfies
\begin{equation}
E_k-\nu\epsilon k_\perp
\geq E_k-|\nu|k_\perp>0,
\label{eq:bc-047}
\end{equation}
The joint limit therefore preserves the protection against rotation-induced instabilities provided by the bounded system. In the massless case, the zero-momentum singularity of the thermal logarithm is understood under the integral.

Taking the continuum limit of the finite-cylinder mode count thus yields the global pure summation spectrum in terms of the $\zeta$ measure and the corresponding global potential. The state norm already includes spatial integration, so local information is no longer explicit.

\subsection{Continuum limit of the local thermodynamic potential and its consistency with the global description}
To recover the local description, we start from the bounded-system eigenstates and their normalization, construct the summation spectrum and pure summation spectrum in the continuum limit, and compare the two orders of spatial integration and mode summation.

As $R\to\infty$, the discrete radial momentum $k_{\perp,lm}$ becomes a continuous variable $k_\perp$, with spatial eigenstates
\begin{equation}
\langle\vec{x}|k_\perp,l,k_z\rangle
=
J_l(k_\perp\rho)e^{il\theta-ik_zz}.
\label{eq:bc-048}
\end{equation}
The continuous Bessel modes obey the radial orthogonality relation
\begin{equation}
\int_0^\infty\rho\,d\rho\,
J_l(k_\perp\rho)J_l(k_\perp'\rho)
=
\frac{\delta(k_\perp-k_\perp')}{k_\perp}.
\label{eq:bc-049}
\end{equation}
Their radial normalization factor is
\[
     N_{l,m}=\lim_{R\rightarrow +\infty}\int_0^R \rho d\rho J_l(k_\perp \rho)^2=\frac{1}{k_\perp}\delta(k_\perp-k_\perp).
\]
To relate this normalization to that of the original discrete spectrum, we take the momentum interval occupied by each radial mode to be the adjacent-level spacing $\Delta k_\perp$ and use the correspondence
\[
\delta(0)\ \longleftrightarrow\
\frac1{dk_\perp}
=
\frac1{\Delta k_\perp}.
\]
Here $dk_\perp=\Delta k_\perp$ is the small interval associated with one discrete mode in the continuum limit. It follows that
\begin{equation}
N_{l,m}
\simeq
\frac1{k_\perp\Delta k_\perp}
=
\frac{R}{k_\perp}
\zeta\!\left(\frac{|y|}{k_\perp}\right).
\label{eq:bc-052}
\end{equation}
This leading-order expression also agrees with the large-order asymptotics of the finite-cylinder normalization $N_{l,m}=R^2J_{l+1}^2(j_{l,m})/2$, as shown in Appendix~\ref{B}.

Using the discrete-to-continuous correspondence
\begin{equation}
\frac{\delta_{mm'}}{\Delta k_\perp}
\longrightarrow
\delta(k_\perp-k_\perp'),
\label{eq:bc-053}
\end{equation}
we recover the spatial orthogonality relation
\begin{equation}
\langle k_\perp',l',k_z'|k_\perp,l,k_z\rangle=
(2\pi)^2
\frac{\delta(k_\perp-k_\perp')}{k_\perp}
\delta_{ll'}\delta(k_z-k_z').
\label{eq:bc-054}
\end{equation}
Keeping the finite cylinder as the reference for volume normalization, the state norm is
\begin{equation}
\langle k_\perp,l,k_z|k_\perp,l,k_z\rangle
\simeq
\frac{2\pi HR}{k_\perp}
\zeta\!\left(\frac{|y|}{k_\perp}\right).
\label{eq:bc-055}
\end{equation}
Equation~\eqref{eq:bc-052} then gives the summation spectrum:
\begin{equation}
\begin{aligned}
\sum_{k_{\perp},l,k_z}&=\sum_{l,m}\int \frac{dk_z}{(2\pi)^2 N_{l,m}}
\simeq
\sum_l\int_{|l|/R}^\infty k_\perp\,dk_\perp
\int\frac{dk_z}{(2\pi)^2}\\
&\simeq R\int dy \int_{|y|}^{+\infty} k_\perp dk_\perp \int\frac{dk_z}{(2\pi)^2}\\
&=\int_0^\infty k_\perp\,dk_\perp
\int\frac{dk_z}{(2\pi)^2}
R\int_{-k_\perp}^{k_\perp}dy.
\end{aligned}
\label{eq:bc-056}
\end{equation}
The continuous angular-momentum integral corresponds to the mode sum
\begin{equation}
R\int_{-k_\perp}^{k_\perp}dy
\ \longleftrightarrow\
\sum_{|l|\leq k_\perp R}.
\label{eq:bc-057}
\end{equation}
For any fixed $k_\perp>0$, this range expands with $R$ and eventually includes every integer angular momentum. The continuum summation spectrum therefore takes the form
\begin{equation}
\sum_{k_\perp,l,k_z}
\longrightarrow
\int_0^\infty k_\perp\,dk_\perp
\int\frac{dk_z}{(2\pi)^2}
\sum_{l=-\infty}^{\infty}.
\label{eq:bc-058}
\end{equation}
This expression also follows directly from continuous-mode orthogonality and Eq.~\eqref{eq:bc-012}.

Combining the summation spectrum with the state norm, while retaining their common scaling range in the global limit, gives
\begin{equation}
\begin{aligned}
\widehat{\sum}_{k_\perp,l,k_z}
&=
\sum_{k_\perp,l,k_z}
\langle k_\perp,l,k_z|k_\perp,l,k_z\rangle\\
&\simeq
\int_0^\infty k_\perp\,dk_\perp
\int\frac{dk_z}{(2\pi)^2}
R\int_{-k_\perp}^{k_\perp}dy
\frac{2\pi HR}{k_\perp}
\zeta\!\left(\frac{|y|}{k_\perp}\right)\\
&=
HR^2\int_0^\infty k_\perp\,dk_\perp
\int_{-1}^{1}d\epsilon\,\zeta(\epsilon)
\int\frac{dk_z}{2\pi},
\end{aligned}
\label{eq:bc-059}
\end{equation}
where $\epsilon=y/k_\perp$. This agrees with the global pure summation spectrum obtained by taking the continuum limit of the finite-system mode count directly.

Alternatively, keeping the state norm as a spatial integral gives the local representation
\begin{equation}
\begin{aligned}
\widehat{\sum}_{k_\perp,l,k_z}
&=
\int_Dd^3 \vec{x}\,
\sum_{k_\perp,l,k_z}
\langle k_\perp,l,k_z|\vec{x}\rangle
\langle\vec{x}|k_\perp,l,k_z\rangle\\
&\simeq
2\pi H\int_0^R\rho\,d\rho
\int_0^\infty k_\perp\,dk_\perp
\int\frac{dk_z}{(2\pi)^2}
\sum_{l=-\infty}^{\infty}J_l^2(k_\perp\rho).
\end{aligned}
\label{eq:bc-060}
\end{equation}
This recovers the Bessel weight of the usual unbounded calculation. The unbounded local spectrum can thus be derived from a bounded system rather than introduced independently. The corresponding local thermodynamic potential is
\begin{equation}
\widetilde\Omega_{\rm loc}(\rho)=\int_{0}^{+\infty} k_\perp dk_\perp \int\frac{dk_z}{(2\pi)^2}\sum_{l=-\infty}^{\infty} J_l(k_{\perp}\rho)^2\left[\frac{E_k}{2}+T \ln \left(1-e^{-\beta(E_k-\omega l)} \right)\right]
\label{eq:bc-061}
\end{equation}
where $E_k=\sqrt{k_\perp^2+k_z^2+\mu^2}$. The absence of an explicit boundary condition therefore does not detach the local expression from its bounded-system setting. An unbounded basis alone does not remove the boundary and causality constraints on its real-rotation interpretation, and the unrestricted angular-momentum sum cannot be used directly at arbitrary fixed nonzero $\omega$.

To check consistency, we compare the local representation, in which the $l$ sum is performed first and spatial dependence is carried by the Bessel weight, with the global representation, in which space is integrated first and the angular-momentum distribution is encoded in $\zeta$. Let $f(\omega l)$ denote the weight associated with the rotational level shift, suppressing other parameters. We must verify
\begin{equation}
\lim_{R\to\infty}\frac1{R^2}
\int_0^R\rho\,d\rho
\sum_{|l|\leq k_\perp R} 
J_l^2(k_\perp\rho)
f\!\left(\frac{\nu l}{R}\right)
=
\int_{-1}^{1}d\epsilon\,
\zeta(\epsilon)f(\nu k_\perp\epsilon).
\label{eq:bc-062}
\end{equation}
We first consider the even angular-momentum moments:
\begin{equation}
M_{2n}(u)
\equiv
\sum_{l\in\mathbb Z}l^{2n}J_l^2(u)
=
(-1)^n
\left.
\frac{d^{2n}}{d\theta^{2n}}
J_0\!\left(2u\sin\frac\theta2\right)
\right|_{\theta=0}.
\label{eq:bc-063}
\end{equation}
Odd moments vanish because $J_{-l}^2=J_l^2$. The first few even moments are
\begin{equation}
M_0=1,\qquad
M_2=\frac{u^2}{2},\qquad
M_4=\frac38u^4+\frac12u^2.
\label{eq:bc-064}
\end{equation}
In general,
\begin{equation}
M_{2n}(u)
=
C_{2n}u^{2n}+\text{lower-order terms},
\qquad
C_{2n}=\frac{(2n)!}{4^n(n!)^2}.
\label{eq:bc-065}
\end{equation}
For each fixed moment order $n$, the tail beyond $|l|=k_\perp R$ does not affect the leading result. We may therefore use the full integer-sum identities to obtain
\begin{equation}
\begin{aligned}
\frac1{R^2}
\int_0^R\rho\,d\rho
\sum_{l\in\mathbb Z}J_l^2(k_\perp\rho)
\left(\frac{\nu l}{R}\right)^{2n}
&=
\left(\frac{\nu}{R}\right)^{2n}
\int_0^1x\,dx\,M_{2n}(k_\perp Rx)\\
&\longrightarrow
(\nu k_\perp)^{2n}\frac{C_{2n}}{2n+2}.
\end{aligned}
\label{eq:bc-066}
\end{equation}
Integrating over space first instead gives the global $\zeta$-weighted expression
\begin{equation}
(\nu k_\perp)^{2n}
\int_{-1}^{1}d\epsilon\,
\epsilon^{2n}\zeta(\epsilon).
\label{eq:bc-067}
\end{equation}
Substituting the analytic form of $\zeta$, we find
\begin{equation}
\int_{-1}^{1}d\epsilon\,
\epsilon^{2n}\zeta(\epsilon)
=
\frac1\pi
\int_{-1}^{1}d\epsilon\,
\epsilon^{2n}\sqrt{1-\epsilon^2}
=
\frac{(2n)!}{2\,4^n n!(n+1)!}=
\frac{C_{2n}}{2n+2}.
\label{eq:bc-068}
\end{equation}
Thus every even moment agrees for the two orders of summation and integration.

For an analytic weight admitting term-by-term expansion over the interval of interest,
\begin{equation}
f(a)=\sum_{n=0}^{\infty}\frac{f^{(n)}(0)}{n!}a^n,
\label{eq:bc-069}
\end{equation}
the vanishing odd moments and the even-moment identities give
\begin{equation}
\begin{aligned}
&\lim_{R\to\infty}\frac1{R^2}
\int_0^R\rho\,d\rho
\sum_{|l|\leq k_\perp R}
J_l^2(k_\perp\rho)
f\!\left(\frac{\nu l}{R}\right)\\
&\quad=
\sum_{n=0}^{\infty}
\frac{f^{(2n)}(0)}{(2n)!}
(\nu k_\perp)^{2n}
\frac{C_{2n}}{2n+2}\\
&\quad=
\int_{-1}^{1}d\epsilon\,
\zeta(\epsilon)f(\nu k_\perp\epsilon).
\end{aligned}
\label{eq:bc-070}
\end{equation}
The spatial average of the local potential is consequently
\begin{equation}
\begin{aligned}
\widetilde\Omega_{\rm glob}
&=
\lim_{\substack{R\to\infty\\ \omega R\to\nu}}
\frac{2}{R^2}
\int_0^R\rho\,d\rho\,\widetilde\Omega_{\rm loc}(\rho;R)\\
&=
\frac1{2\pi^2}
\int_0^\infty k_\perp\,dk_\perp
\int_{-\infty}^{\infty}dk_z
\int_{-1}^{1}d\epsilon\,\zeta(\epsilon)
\left[
\frac{E_k}{2}
+
T\ln\!\left(
1-e^{-\beta(E_k-\nu\epsilon k_\perp)}
\right)
\right],
\end{aligned}
\label{eq:bc-071}
\end{equation}
in agreement with the global result derived above.

Interpreting continuum state normalization through discrete-mode spacings therefore gives two consistent representations. The global pure summation spectrum, constructed from state norms, reproduces the direct continuum limit of mode counting, while its local representation recovers the usual unbounded Bessel form. The moment identities establish their equivalence under the two orders of integration and summation. Although the boundary disappears explicitly from the local expression, its real-rotation application remains subject to the boundary and causality requirements of the original system. The correspondence with global thermodynamics must retain the scaling relation between angular velocity and system size.

\section{Perturbative confinement under imaginary rotation: joint limit and finite-size effects}
\label{sec:application}
Previous one-loop studies of Yang--Mills theory in an unbounded Bessel basis found that a finite dimensionless imaginary angular velocity $\beta\Omega_I$ can produce a center-symmetric minimum of the Polyakov-loop potential, corresponding to a perturbative confinement phase \cite{Chen:2022smf}. We now ask whether this mechanism survives when angular velocity remains tied to system size.

In the unbounded Bessel basis, the adopted gauge fixing yields cancellation between the unphysical polarization contributions and the Faddeev--Popov determinant, leaving two transverse polarizations \cite{Chen:2022smf,Zhang:2026ctc}. Following Ref.~\cite{Jiang:2023zzu,Jiang:2024zsw,Chen:2022smf}, we implement finite radial size by imposing a homogeneous Dirichlet condition on the Bessel radial factor in the one-loop mode sum, discretizing transverse momentum into a Bessel-zero spectrum. This radial zero condition is also adopted in the construction of rotating gauge-field propagators in Ref.~\cite{Salvio:2026ewl}. As discussed in the Introduction, this prescription introduces an angular-momentum-dependent lower bound on radial momentum, excluding infrared long-wavelength modes of the unbounded spectrum and encoding finite-boundary effects at the spectral level. This spectral treatment and field-theoretic boundary conditions, which directly constrain the fields at the boundary, address different aspects of a finite boundary; the latter must also be compatible with the dynamics and allowed gauge transformations. We have not established their full correspondence, including compatible boundary domains for the gauge-field and Faddeev--Popov operators. Here we study the joint limit and finite-size effects on perturbative confinement within the above radial spectral prescription; the finite-size potential and its analytic exclusion bounds refer to this prescription. We treat spatial inhomogeneity in the local-density approximation (LDA), taking the Polyakov-loop background to be locally constant and neglecting its spatial derivatives.

\subsection{Spin-rotation coupling as the mechanism of perturbative confinement}
To identify the mechanism of imaginary-rotation-induced perturbative confinement, we first separate the spin-rotation and orbital-rotation contributions to the local one-loop potential. For a spatially homogeneous Polyakov-loop background $\boldsymbol\phi$, let $\boldsymbol \alpha$ denote the gauge-group roots and define
\begin{equation}
\phi_\alpha=\boldsymbol \phi \cdot \boldsymbol\alpha,\qquad
k=\sqrt{k_\perp^2+k_z^2}.
\label{eq:bc-072}
\end{equation}
In the unbounded Bessel basis, rotation couples to the total 
angular-momentum quantum number $m$, while the two remaining 
polarization contributions carry radial weights $J_{m\pm1}^2$. 
Omitting background-independent terms and relabeling $m=l+s$ 
with $s=\pm1$, the local thermodynamic potential can be written as
\begin{equation}
\begin{aligned}
\widetilde\Omega_{\rm loc}(\rho)
={}&
T\sum_\alpha\sum_{l\in\mathbb Z}\sum_{s=\pm1}
\int_0^\infty k_\perp\,dk_\perp
\int_{-\infty}^{\infty}\frac{dk_z}{(2\pi)^2}
J_l^2(k_\perp\rho)\\
&\times
\operatorname{Re}\ln\!\left[
1-e^{-\beta[k-i\Omega_I(l+s)]+i\phi_\alpha}
\right].
\end{aligned}
\label{eq:bc-073}
\end{equation}
Here $\sum_\alpha$ runs over all roots. The index $l$ labels the
orbital angular dependence of the spatial wave function, while
$s=\pm1$ is the spin-rotation weight of the corresponding vector
component along the rotation axis. We use this mode decomposition
to distinguish orbital-rotation and spin-rotation contributions,
without assuming separately gauge-invariant gluon spin and orbital
angular-momentum operators. The spin-rotation contribution appears
as the shift $s$ in the thermal weight: $J_l^2$ is paired with
$i\Omega_I(l+s)$ rather than $i\Omega_I l$. As we show below,
this shift is essential for the perturbative confinement mechanism
considered here.

Introducing dimensionless variables,
\begin{equation}
\widetilde\rho=T\rho=\mathcal R x,\qquad \mathcal R=RT,
\qquad
\widetilde\Omega_I=\beta\Omega_I=\nu_I/\mathcal R,
\qquad
V_{\rm loc}=\beta^4\widetilde\Omega_{\rm loc},
\label{eq:bc-074}
\end{equation}
and carrying out the angular-momentum sum and momentum integrals, we obtain
\begin{equation}
V_{\rm loc}(x,\boldsymbol\phi;\nu_I,\mathcal R)
=
-\frac1{\pi^2}
\sum_\alpha\sum_{n=1}^\infty
\frac{
\displaystyle\sum_{s=\pm1}
\cos\!\left[n(\phi_\alpha+s\widetilde\Omega_I)\right]
}{
\left[
n^2+4\widetilde\rho^{\,2}
\sin^2(n\widetilde\Omega_I/2)
\right]^2
}.
\label{eq:bc-075}
\end{equation}
The derivation is given in Appendix~\ref{C}. The two rotational contributions are explicit: orbital rotation enters the strictly positive denominator, while spin rotation can change the signs of the background-field Fourier coefficients through $\cos(n\widetilde\Omega_I)$. To test whether orbital rotation alone can induce perturbative confinement, we omit the spin-rotation shift $s\widetilde\Omega_I$ and obtain
\begin{equation}
V_{\rm loc}^{\rm orb}(x,\boldsymbol\phi;\nu_I,\mathcal R)
=
-\frac2{\pi^2}
\sum_\alpha\sum_{n=1}^\infty
\frac{\cos(n\phi_\alpha)}
{\left[
n^2+4\widetilde\rho^{\,2}
\sin^2(n\widetilde\Omega_I/2)
\right]^2}.
\label{eq:bc-076}
\end{equation}
Let $\phi_{0,\alpha}$ be the root phases of a reference background $\boldsymbol\phi_0$ satisfying
\begin{equation}
\phi_{0,\alpha}
=0\pmod{2\pi}
\label{eq:bc-077}
\end{equation}
For $\mathrm{SU}(N)$, these are deconfined vacua with the Polyakov loop equal to a center element. The potential difference is
\begin{equation}
\begin{aligned}
&V_{\rm loc}^{\rm orb}(x,\boldsymbol\phi;\nu_I,\mathcal R)
-
V_{\rm loc}^{\rm orb}(x,\boldsymbol\phi_0;\nu_I,\mathcal R)\\
&\quad=
\frac2{\pi^2}
\sum_\alpha\sum_{n=1}^\infty
\frac{1-\cos(n\phi_\alpha)}
{\left[
n^2+4\widetilde\rho^{\,2}
\sin^2(n\widetilde\Omega_I/2)
\right]^2}
\geq0.
\end{aligned}
\label{eq:bc-078}
\end{equation}
Orbital rotation alone therefore cannot lower any background below these configurations in the local one-loop potential. It modifies the shape, curvature, and relative Fourier weights of the potential while preserving this class of global minima. Restoring the spin-rotation shift introduces $\cos(n\widetilde\Omega_I)$, which need not be positive. The potential difference is then no longer nonnegative term by term, and the deconfined minimum can become unstable. Thus \textbf{spin-rotation coupling is a key ingredient for perturbative confinement in the one-loop continuum potential considered here; orbital-rotation coupling alone cannot induce this change in vacuum structure.}

One might object that confinement is a property of the full $\mathrm{SU}(N)$ gauge theory and that spin is intrinsic to gauge bosons, making a separate examination of spin and orbital contributions seem artificial. In a finite system, however, angular velocity is tied to system size, and the two couplings scale differently. The spin quantum number $s$ remains finite, so the spin-rotation shift $\Omega_I s$ vanishes as $R$ grows at fixed $\Omega_I R$, whereas orbital angular momentum can grow with $R$, keeping $\Omega_I l$ finite. This difference makes their separation necessary in a finite-volume analysis. If $\widetilde\Omega_I$ is unrestricted, spin-rotation coupling cannot be neglected. We next examine which contributions survive the joint limit of the bounded system.

\subsection{Thermodynamic potential and perturbative confinement in the joint limit}
As discussed in Section~\ref{sec:theory}, using continuous-spectrum expressions in an unbounded Bessel basis to describe the large-size behavior of a bounded, causality-compatible real-rotation system requires retaining the relation between angular velocity and system size. We therefore consider the joint limit at fixed temperature and fixed $\nu_I=\Omega_I R$. Although $\beta\Omega_I\to0$, large-angular-momentum modes at fixed $x=\rho/R<1$ can retain finite $\beta\Omega_I l$. Vanishing angular velocity alone therefore does not exclude perturbative confinement: we must distinguish spin-rotation from orbital-rotation coupling and determine whether the surviving contribution changes the vacuum structure. In this limit,
\begin{equation}
\widetilde\Omega_I
=\frac{\nu_I}{\mathcal{R}}\to0,
\qquad
\widetilde\rho\equiv\rho T=x\mathcal{R}\to\infty,
\qquad
\widetilde\rho\,\widetilde\Omega_I=\nu_I x.
\label{eq:bc-079}
\end{equation}
The rotational shift of the fixed spin quantum number $s=\pm1$ therefore vanishes. To see explicitly how the spin-induced mismatch between the level shift and Bessel weight disappears, consider the local mode-sum structure
\begin{equation}
\sum_{l\in\mathbb Z}J_l^2(k_\perp\rho)
\sum_{s=\pm1}
f\!\left(k_\perp,\widetilde\Omega_I(l+s)\right).
\label{eq:bc-080}
\end{equation}
Keeping the even-power expansion of the thermal weight gives
\begin{equation}
\sum_{N=0}^{\infty}
\frac{\partial_a^{2N}f(k_\perp,0)}{(2N)!}
\,\widetilde\Omega_I^{\,2N}
\sum_{l,s}J_l^2(k_\perp\rho)(l+s)^{2N}.
\label{eq:bc-081}
\end{equation}
Using $\sum_{s=\pm1}s^{2q}=2$ and $\sum_{s=\pm1}s^{2q+1}=0$, we find
\begin{equation}
\sum_{l,s}J_l^2(k_\perp\rho)(l+s)^{2N}
=
2\sum_{q=0}^{N}
\binom{2N}{2q}
\sum_lJ_l^2(k_\perp\rho)l^{2N-2q}.
\label{eq:bc-082}
\end{equation}
As $R\to\infty$, every lower-power contribution with $q\ge1$ vanishes, leaving
\begin{equation}
\sum_{l,s}J_l^2(k_\perp\rho)
\bigl[\widetilde\Omega_I(l+s)\bigr]^{2N}
\simeq
2\sum_lJ_l^2(k_\perp\rho)
(\widetilde\Omega_I l)^{2N}.
\label{eq:bc-083}
\end{equation}
Thus the mismatch between $\widetilde\Omega_I(l+s)$ and the Bessel weight $J_l^2$ disappears in the joint limit, while orbital angular momentum growing with system size retains a finite effect. Physically, the causality constraint forces angular velocity to decrease as the system grows. Only orbital angular momentum that grows with the same scale can compensate for this suppression. This picture is qualitatively consistent with spatial trends in related lattice and QCD effective-model studies: the response is weaker near the rotation axis, where spin contributions dominate, and stronger away from the axis \cite{Wang:2018zrn,Braguta:2024zpi}.

The local thermodynamic potential in the joint limit becomes
\begin{equation}
\begin{aligned}
\widetilde\Omega_{\rm loc}(\rho,\boldsymbol\phi)
={}&
2T\sum_{\alpha}\sum_{l\in\mathbb Z}
\int_0^\infty k_\perp\,dk_\perp
\int_{-\infty}^{\infty}\frac{dk_z}{(2\pi)^2}
J_l^2(k_\perp\rho)\\
&\times
\operatorname{Re}\ln\!\left[
1-\exp\!\left(
-\beta k+i\phi_\alpha+i\widetilde\Omega_I l
\right)
\right],
\end{aligned}
\label{eq:bc-084}
\end{equation}
The spin shift has vanished, while the orbital phase remains in the thermal weight. Expanding the logarithm in Eq.~\eqref{eq:bc-084} and performing the momentum integrals as in Appendix~\ref{C} gives the local potential. Equivalently, it follows directly by taking the joint limit of Eq.~\eqref{eq:bc-075}:
\begin{equation}
\begin{aligned}
V_{\rm loc}(x,\boldsymbol\phi;\nu_I)
&=
-\frac{1}{\pi^2}
\sum_{\alpha}\sum_{n=1}^\infty \lim_{\substack{R\to\infty\\ \Omega_I R\to\nu_I}}
\frac{
\sum_{s=\pm1}\cos \left[n(\phi_\alpha+s\widetilde\Omega_I)\right]
}{
\left[
n^2+4\widetilde\rho^2\sin^2(n\widetilde\Omega_I/2)
\right]^2}\\
&=-\frac{2}{\pi^2}
\sum_{\alpha}\sum_{n=1}^\infty 
\frac{
\cos (n\phi_\alpha)
}{n^4
\left[1+(\nu_I x)^2\right]^2}.
\end{aligned}
\label{eq:bc-085}
\end{equation}
Equivalently,
\begin{equation}
V_{\rm loc}(x,\boldsymbol\phi;\nu_I)
=
\frac{V_0(\boldsymbol\phi)}
{\left[1+(\nu_I x)^2\right]^2}.
\label{eq:joint-local-potential}
\end{equation}
The nonrotating potential is defined as
\begin{equation}
V_0(\boldsymbol\phi)
\equiv
-\frac{2}{\pi^2}
\sum_{\alpha}\sum_{n=1}^{\infty}
\frac{\cos(n\phi_\alpha)}{n^4}.
\label{eq:zero-rotation-potential}
\end{equation}
For $\mathrm{SU}(2)$, with the normalization adopted in this paper,
\begin{equation}
V_0^{\mathrm{SU}(2)}(\phi)
=
-\frac{2\pi^2}{45}
+\frac{\bar\phi^2}{3}
-\frac{\bar\phi^3}{3\pi}
+\frac{\bar\phi^4}{12\pi^2},
\qquad
\bar\phi=\phi\bmod 2\pi\in[0,2\pi].
\label{eq:bc-086}
\end{equation}
The local rotational response is a positive prefactor multiplying $V_0$. Imaginary rotation changes only the overall amplitude, suppressing it more strongly as angular velocity increases. The suppression also grows with distance from the axis, reflecting the stronger orbital contribution. The location of the minimum with respect to the background field remains unchanged, so orbital rotation cannot produce perturbative confinement. On the axis, $x=0$, the orbital contribution leaves the local potential unchanged, consistent with $J_l(0)=\delta_{l0}$.

For a spatially homogeneous background $\boldsymbol\phi$, the $\zeta$ measure in the global pure summation spectrum gives the dimensionless global potential $V_{\rm glob}\equiv\beta^4\widetilde\Omega_{\rm glob}$
\begin{equation}
\begin{aligned}
V_{\rm glob}(\boldsymbol\phi,\nu_I)
={}&
\frac{1}{2\pi^2}
\sum_\alpha\sum_{s=\pm1}
\int_0^\infty \tilde k_\perp\,d\tilde k_\perp
\int_{-1}^{1}d\epsilon\,\zeta(\epsilon)
\int_{-\infty}^{\infty}d\tilde k_z\\
&\times
\operatorname{Re}\ln\!\left[
1-\exp\!\left(
-\tilde k+i\phi_\alpha+i\epsilon \tilde k_\perp\nu_I
\right)
\right],
\end{aligned}
\label{eq:bc-087}
\end{equation}
Here $\tilde k_\perp=\beta k_\perp$, $\tilde k_z=\beta k_z$, and $\tilde k=\sqrt{\tilde k_\perp^2+\tilde k_z^2}$ are dimensionless. Although the spin-rotation shift vanishes, $\sum_{s=\pm1}$ still counts the two transverse polarizations and is independent of the root sum $\sum_\alpha$. Expanding the logarithm and evaluating the integrals yields (see Appendix~\ref{D})
\begin{equation}
V_{\rm glob}(\boldsymbol\phi,\nu_I)
=
\frac{V_0(\boldsymbol\phi)}{1+\nu_I^2}.
\label{eq:bc-088}
\end{equation}
For a homogeneous background, imaginary rotation therefore also rescales the global potential without changing the location of its minima in $\boldsymbol\phi$.

The local and global results agree under the cylindrical spatial average:
\begin{equation}
2\int_0^1x\,dx\,
V_{\rm loc}(x,\boldsymbol\phi;\nu_I)
=
2V_0(\boldsymbol\phi)
\int_0^1\frac{x\,dx}{[1+(\nu_I x)^2]^2}
=
\frac{V_0(\boldsymbol\phi)}{1+\nu_I^2}
=
V_{\rm glob}(\boldsymbol\phi,\nu_I).
\label{eq:bc-089}
\end{equation}
The spin-rotation coupling thus vanishes in the joint limit, while orbital rotation multiplies both potentials by positive factors independent of $\boldsymbol\phi$. Their minima coincide with those of $V_0$. The surviving orbital contribution cannot move the minimum to a center-symmetric background and therefore cannot induce perturbative confinement in the joint limit subject to the causality constraint.

\textbf{Retaining the scaling relation between angular velocity and system size gives an imaginary-rotation potential with a well-defined continuation to real rotation, in agreement with a direct real-rotation calculation.} Under
\begin{equation}
\nu_I\longrightarrow-i\nu,
\qquad \nu=\omega R,
\label{eq:bc-090}
\end{equation}
we obtain
\begin{equation}
V_{\rm glob}(\boldsymbol\phi,\nu)
=
\frac{V_0(\boldsymbol\phi)}{1-\nu^2},
\qquad
V_{\rm loc}(x,\boldsymbol\phi,\nu)
=
\frac{V_0(\boldsymbol\phi)}{[1-(\nu x)^2]^2}.
\label{eq:bc-091}
\end{equation}
As $\nu\to1^{-}$, the global potential diverges; the local potential has the corresponding divergence as $x\to1$ and $\nu\to1^{-}$. This behavior is consistent with the light-cylinder condition $|\omega|R<1$. 
The results also admit a simple thermodynamic interpretation in terms of the Tolman--Ehrenfest effect \cite{Chernodub:2022veq}. For a system in rigidly rotating global equilibrium, the local temperature measured by a comoving observer is
\[
 T_{\rm loc}(\rho)=\frac{T}{\sqrt{1-\omega^2\rho^2}}
 =\frac{T}{\sqrt{1-(\nu x)^2}}.
 \]
 Since the nonrotating massless one-loop potential scales as \(T^4\) at fixed background phases, replacing \(T\) by \(T_{\rm loc}\) reproduces precisely the local rotational factor obtained above. 
 \[
\widetilde\Omega_{\rm loc}=T^4 V_{\rm loc}=T_{\rm loc}^4 V_0(\boldsymbol\phi)
 \]
  Its spatial average likewise reproduces the global factor \(1/(1-\nu^2)\).  Thus, in the joint limit, the surviving orbital contribution admits a Tolman--Ehrenfest interpretation, whereas the spin-rotation shift vanishes. The microscopic spectral calculation demonstrates how this thermodynamic behavior emerges from a bounded system.

Real rotation preserves the deconfined minimum and increases the curvature around it, raising the free-energy cost of deviations from that minimum. In the usual one-loop effective-theory interpretation, with appropriate field and kinetic normalizations, this curvature determines the static chromoelectric screening scale. A larger curvature corresponds to a larger Debye mass and a shorter screening length, indicating stronger screening of static chromoelectric perturbations. The local curvature increases more strongly farther from the axis. Real rotation therefore strengthens the stability of the deconfined minimum and modifies the spatial screening response without changing the phase structure found here. This result alone does not imply a lower deconfinement critical temperature, because the calculation does not yet include a comparison with a complete low-temperature nonperturbative confining branch.

\subsection{Finite-size effects}

In the joint limit at fixed temperature and fixed $\nu_I=\Omega_I R$, angular velocity vanishes as the system grows. Since $s=\pm1$ remains finite, the spin-rotation shift
\begin{equation}
s\widetilde\Omega_I=\frac{s\nu_I}{\mathcal R}
\label{eq:bc-092}
\end{equation}
is suppressed and eventually vanishes, whereas large-angular-momentum modes retain a finite orbital contribution. Since this surviving contribution cannot induce perturbative confinement, we turn to finite size. At finite thermal radius $\mathcal R\equiv RT$, the spin-rotation shift need not vanish. Decreasing $\mathcal R$ at fixed $\nu_I$ can enhance it sufficiently to change the vacuum structure and induce perturbative confinement.

Finite size also modifies the orbital contribution through the discrete boundary spectrum. Before determining whether perturbative confinement occurs, we must establish whether this changes the respective roles of spin and orbital rotation in selecting the vacuum.

With $\tilde k_{\perp,lm}=j_{l,m}/\mathcal R$, expanding the thermal logarithm and performing the axial momentum integral gives the dimensionless local potential~\cite{Jiang:2023zzu,Jiang:2024zsw,Chen:2022smf}:
\begin{equation}
\begin{aligned}
V_{\rm loc}(x,\boldsymbol\phi;\nu_I,\mathcal R)
={}&
-\frac1{2\pi^2}
\sum_\alpha\sum_{n=1}^{\infty}
\frac{\displaystyle\sum_{s=\pm1}
\cos\!\left[n(\phi_\alpha+s\widetilde\Omega_I)\right]}{n}\\
&\times
\sum_{l\in\mathbb Z}\sum_{m=1}^{\infty}
\cos(n\widetilde\Omega_I l)\,
\tilde k_{\perp,lm}K_1(n\tilde k_{\perp,lm})
\frac{2J_l^2(j_{l,m}x)}
{\mathcal R^2J_{l+1}^2(j_{l,m})}.
\end{aligned}
\label{eq:bc-095}
\end{equation}
Here $K_1$ is the modified Bessel function of the second kind. Define the orbital spectral coefficient
\begin{equation}
f_n(x;\mathcal R,\widetilde\Omega_I)
=
\sum_{l,m}
\cos(n\widetilde\Omega_I l)\,
\frac{2j_{l,m}K_1(nj_{l,m}/\mathcal R)}
{\mathcal R^3J_{l+1}^2(j_{l,m})}
J_l^2(j_{l,m}x),
\label{eq:orbital-coefficient-definition}
\end{equation}
so that the effective potential becomes
\begin{equation}
V_{\rm loc}(x,\boldsymbol\phi;\nu_I,\mathcal R)
=
-\frac1{\pi^2}
\sum_\alpha\sum_{n=1}^{\infty}
\frac{f_n(x;\mathcal R,\widetilde\Omega_I)}{n}
\cos(n\phi_\alpha)\cos(n\widetilde\Omega_I).
\label{eq:finite-local-potential}
\end{equation}
At fixed $n\ge1$, $\nu_I$, and $0\le x<1$, the heat-kernel representation in Appendix~\ref{E} gives the joint limit $\mathcal R\to\infty$ with $\widetilde\Omega_I=\nu_I/\mathcal R\to0$:
\begin{equation}
f_n(x;\mathcal R,\widetilde\Omega_I)
\longrightarrow
\frac{2}{n^3[1+(\nu_I x)^2]^2},
\label{eq:fn-joint-limit}
\end{equation}
consistent with the normalization of Eq.~\eqref{eq:joint-local-potential}.
The spin contribution appears explicitly as $\cos(n\widetilde\Omega_I)$, while $f_n$ contains orbital rotation and the discrete boundary spectrum.

At finite radius, $k_{\perp,lm}=j_{l,m}/R$ correlates radial momentum with angular momentum. The unbounded Bessel identity \eqref{eq:bc-063} therefore cannot be applied at a common fixed radial momentum. Individual weights $\cos(n\widetilde\Omega_I l)$ can also change sign, so the sign of the complete spectral sum cannot be inferred term by term. Using
\begin{equation}
bK_1(nb)
=
\frac n4\int_0^\infty\frac{dt}{t^2}
\exp\!\left(-\frac{n^2}{4t}-b^2t\right),
\label{eq:bc-096}
\end{equation}
we can instead express $f_n$ as a positive-weight integral of the disk Dirichlet heat kernel between two rotation-related points. Strict positivity of the interior heat kernel implies
\begin{equation}
f_n(x;\mathcal R,\widetilde\Omega_I)>0,
\qquad
n\geq1,\quad
\mathcal R>0,\quad
0\leq x<1.
\label{eq:bc-097}
\end{equation}
The proof is given in Appendix~\ref{E}. At $x=1$, the Dirichlet condition gives $f_n=0$.

When only orbital rotation is included, positivity of $f_n$ ensures
\begin{equation}
\begin{aligned}
&V_{\rm loc}^{\rm orb}(x,\boldsymbol\phi;\nu_I,\mathcal R)
-
V_{\rm loc}^{\rm orb}(x,\boldsymbol\phi_0;\nu_I,\mathcal R)\\
&\qquad=
\frac1{\pi^2}
\sum_\alpha\sum_{n=1}^{\infty}
\frac{f_n}{n}
\left[1-\cos(n\phi_\alpha)\right]
\geq0.
\end{aligned}
\label{eq:bc-098}
\end{equation}
Thus, at every interior point, orbital rotation alone preserves the deconfined configurations as absolute minima. Finite size and orbital rotation can modify the shape, curvature, and Fourier weights of the potential, but not this class of minima in the absence of spin-rotation coupling.

Restoring the spin-rotation shift gives Fourier coefficients proportional to
\[
f_n(x;\mathcal R,\widetilde\Omega_I)
\cos(n\widetilde\Omega_I).
\]
Since $f_n>0$, their sign changes originate entirely from the spin factor $\cos(n\widetilde\Omega_I)$. Finite size therefore preserves the division of roles: spin rotation enables sign changes of the Fourier coefficients and hence a change in vacuum structure, while orbital rotation and the discrete boundary spectrum determine their magnitudes.

This does not make the minimum of the full potential independent of the orbital spectrum. When the spin factor gives different Fourier orders different signs, their relative weights $f_n$ still influence the competing vacua and the transition point. Whether spin rotation is strong enough to induce perturbative confinement must therefore be determined from the full potential.

Finite size consequently has two effects. At fixed $\nu_I$, a finite $\mathcal R$ preserves the spin-rotation phase, potentially restoring the mechanism lost in the joint limit. At the same time, the discrete boundary spectrum changes the orbital Fourier weights and therefore the realization of that mechanism.

A macroscopic four-dimensional thermal system requires a transverse size much larger than the thermal length $\lambda_T=1/T$,
\begin{equation}
\mathcal R=RT\gg1.
\label{eq:bc-100}
\end{equation}
Longer correlation or screening lengths can impose stronger size requirements. Our analysis shows, however, that within the rotational constraint $|\nu_I|<1$, spin-rotation coupling can induce perturbative confinement only at radii smaller than the thermal length.

All potential comparisons below are at fixed $\mathcal R>0$. We use $V_{\rm loc}^{\mathrm{SU}(N)}(x,\boldsymbol\phi;\widetilde\Omega_I)\equiv V_{\rm loc}^{\mathrm{SU}(N)}(x,\boldsymbol\phi;\nu_I=\mathcal R\widetilde\Omega_I,\mathcal R)$ and similarly suppress only the fixed $\mathcal R$ when labeling configurations by the Polyakov matrix, retaining the position argument $x$. The arguments of $\Delta V_2$ and $\Delta V_3$ are ordered as $(x,\widetilde\Omega_I)$. For $\mathrm{SU}(2)$, the root phases are $\phi_\alpha=\pm\phi$, giving
\begin{equation}
V_{\rm loc}^{\mathrm{SU}(2)}(x,\phi;\nu_I,\mathcal R)
=
-\frac2{\pi^2}
\sum_{n=1}^{\infty}
\frac{f_n(x;\mathcal R,\widetilde\Omega_I)}{n}
\cos(n\phi)\cos(n\widetilde\Omega_I).
\label{eq:bc-101}
\end{equation}
The deconfined configuration is $\phi=0$, and the center-symmetric confined configuration is $\phi=\pi$. A necessary condition for the latter to be a global minimum is that its potential not exceed that at $\phi=0$. We therefore define
\begin{equation}
\begin{aligned}
\Delta V_2(x,\widetilde\Omega_I)
&\equiv V_{\rm loc}^{\mathrm{SU}(2)}(x,\pi;\widetilde\Omega_I)-V_{\rm loc}^{\mathrm{SU}(2)}(x,0;\widetilde\Omega_I)\\
&=\frac{4}{\pi^2}\sum_{\substack{n\ge1\\n\ {\rm odd}}}
\frac{f_n(x;\mathcal R,\widetilde\Omega_I)}{n}\cos(n\widetilde\Omega_I).
\end{aligned}
\label{eq:dv2-definition}
\end{equation}
We suppress the fixed $\mathcal R$ in the potential difference and configuration potentials, while retaining all arguments of $f_n$. At $\widetilde\Omega_I=\pi/2$, every odd-order cosine vanishes, and the two configurations have equal potential:
\begin{equation}
V_{\rm loc}^{\mathrm{SU}(2)}(x,\pi;\pi/2)=V_{\rm loc}^{\mathrm{SU}(2)}(x,0;\pi/2)\quad0\le x<1,\ \mathcal R>0
\label{eq:bc-102}
\end{equation}
Appendix~\ref{F} uses the disk Dirichlet heat kernel to prove that, at every interior point,
\begin{equation}
\Delta V_2(x,\widetilde\Omega_I)>0,
\qquad
0\le x<1,\quad |\widetilde\Omega_I|<\frac{\pi}{2}.
\label{eq:bc-103}
\end{equation}
The confined configuration therefore cannot be an absolute minimum of the local potential for $|\widetilde\Omega_I|<\pi/2$. Equality of the two configuration potentials at the endpoints does not establish that either is an absolute minimum. A necessary condition for perturbative confinement is
\begin{equation}
|\widetilde\Omega_I|\geq\frac{\pi}{2}.
\label{eq:bc-104}
\end{equation}
This requires $\mathcal R\leq2|\nu_I|/\pi<2/\pi$, incompatible with the macroscopic thermal condition $\mathcal R\gg1$. It also has two simultaneous consequences:
\begin{enumerate}
\item $R<\frac2\pi\lambda_T\simeq0.64\,\lambda_T$: the transverse radius is smaller than the thermal length.
\item The lowest radial gap obeys
\begin{equation}
\frac{E_{\perp,\min}}T
=
\frac{j_{0,1}}{\mathcal R}
>
\frac{\pi j_{0,1}}2
\simeq3.78,
\label{eq:bc-105}
\end{equation}
where $j_{0,1}\simeq2.4048$. Even the lowest radial mode is strongly Boltzmann suppressed, with still stronger suppression of higher modes.
\end{enumerate}

For $\mathrm{SU}(3)$, let $\boldsymbol\alpha_i$, $i=1,2,3$, denote the three positive roots,
\begin{equation}
   \boldsymbol \alpha_1=(1,0),\quad \boldsymbol\alpha_2=(1/2,\sqrt{3}/2),\quad \boldsymbol \alpha_3=(1/2,-\sqrt{3}/2),
\end{equation}
and define $\phi_{\alpha_i}=(\phi_3,\phi_8)\cdot\boldsymbol\alpha_i$.
The six root phases are $\pm\phi_{\alpha_i}$. Pairing opposite roots gives
\begin{equation}
V_{\rm loc}^{\mathrm{SU}(3)}(x,\boldsymbol \phi;\nu_I,\mathcal R)
=
-\frac2{\pi^2}
\sum_{i=1}^{3}\sum_{n=1}^{\infty}
\frac{f_n(x;\mathcal R,\widetilde\Omega_I)}{n}
\cos(n\phi_{\alpha_i})\cos(n\widetilde\Omega_I).
\end{equation}
We choose the deconfined and center-symmetric configurations as
\begin{equation}
L_{\rm d}=\mathbf1,
\qquad
L_{\rm c}
=
\operatorname{diag}
\left(1,e^{2\pi i/3},e^{-2\pi i/3}\right).
\label{eq:bc-106}
\end{equation}
All root phases vanish in the deconfined configuration. In the center-symmetric configuration, each of the six roots satisfies
\begin{equation}
\cos(n\phi_\alpha)=\cos(2\pi n/3).
\label{eq:bc-107}
\end{equation}
The potential difference is therefore
\begin{equation}
\begin{aligned}
\Delta V_3(x,\widetilde\Omega_I)
&\equiv V_{\rm loc}^{\mathrm{SU}(3)}(x,L_{\rm c};\widetilde\Omega_I)-V_{\rm loc}^{\mathrm{SU}(3)}(x,L_{\rm d};\widetilde\Omega_I)\\
&=
\frac6{\pi^2}
\sum_{n=1}^{\infty}
\frac{f_n}{n}
\left[1-\cos(2\pi n/3)\right]\cos(n\widetilde\Omega_I)\\
&=
\frac9{\pi^2}
\sum_{\substack{n\ge1\\3\nmid n}}
\frac{f_n}{n}\cos(n\widetilde\Omega_I).
\end{aligned}
\label{eq:dv3-definition}
\end{equation}
The same heat-kernel comparison proves
\begin{equation}
\Delta V_3(x,\widetilde\Omega_I)>0,
\qquad
0\le x<1,\quad
|\widetilde\Omega_I|\le\frac{\pi}{3},
\label{eq:bc-108}
\end{equation}
as shown in Appendix~\ref{G}. A necessary condition for a center-symmetric global minimum in $\mathrm{SU}(3)$ is consequently
\begin{equation}
|\widetilde\Omega_I|>\frac{\pi}{3},
\label{eq:bc-109}
\end{equation}
and hence
\begin{equation}
\mathcal R<\frac{3|\nu_I|}{\pi}<\frac3\pi.
\label{eq:bc-110}
\end{equation}
Although weaker than the $\mathrm{SU}(2)$ bound, this condition still requires a thermal radius below unity, incompatible with a macroscopic thermal system.

We illustrate the effects of finite size and spin rotation numerically for
$\mathrm{SU}(2)$ and $\mathrm{SU}(3)$ on the rotation axis.
In the numerical results below, $|L|\equiv N^{-1}|\operatorname{tr}L|$ denotes
the modulus of the normalized fundamental Polyakov loop, with $L$ the
Polyakov matrix evaluated at the minimizing background. Values at $\nu_I=1$
are shown as limiting benchmarks at the boundary of the adopted parameter range.
At $x=0$, only
$l=0$ contributes, so the orbital spectral coefficient is independent of
angular velocity:
\begin{equation}
f_n(0;\mathcal R)
=
\sum_{m=1}^{\infty}
\frac{
2j_{0,m}K_1(nj_{0,m}/\mathcal R)
}{
\mathcal R^3J_1^2(j_{0,m})
}.
\label{eq:bc-111}
\end{equation}

\begin{figure}[t]
    \centering
    \begin{minipage}[b]{0.48\textwidth}
        \centering
        \includegraphics[width=\textwidth]{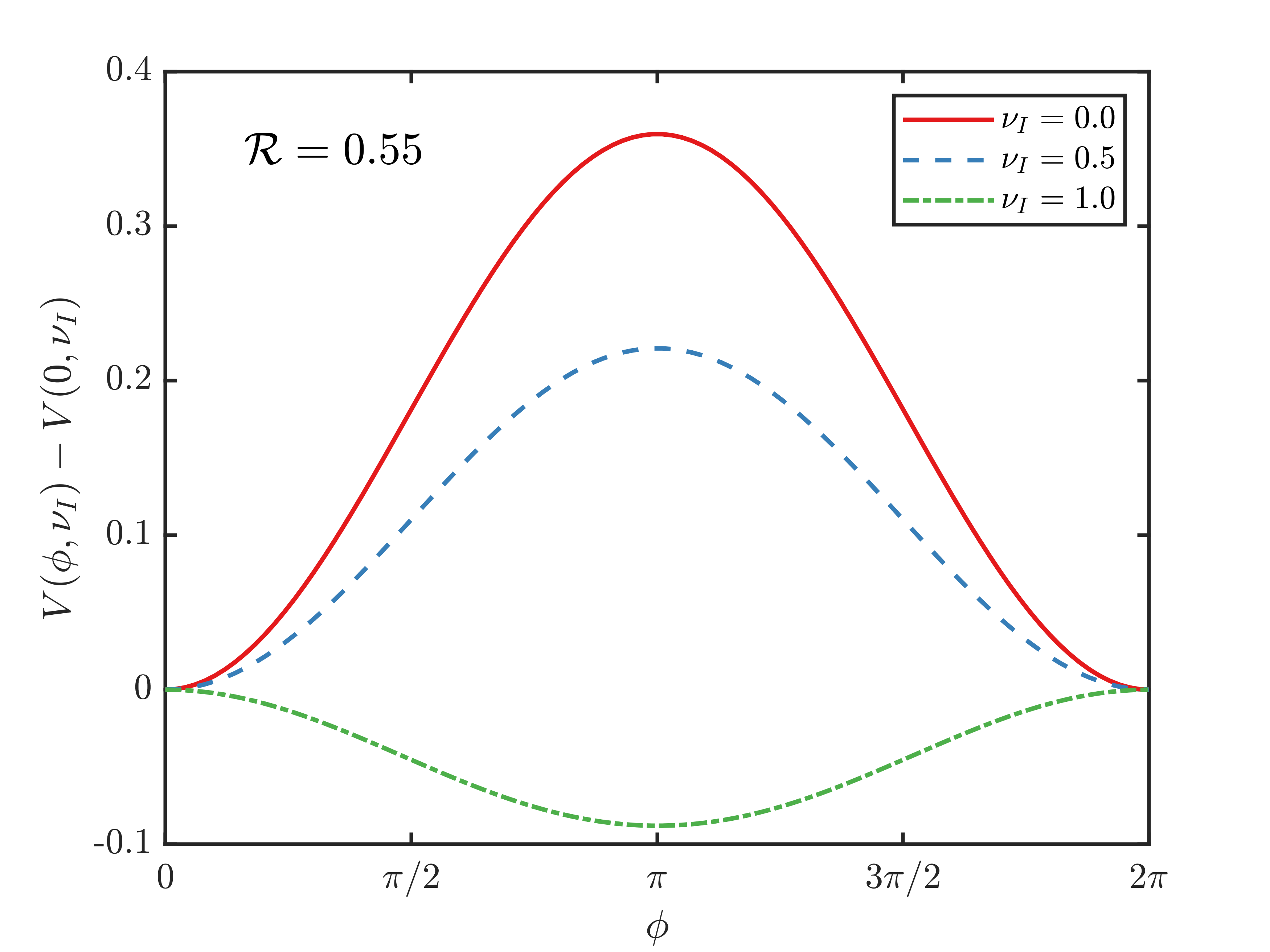}
    \end{minipage}
    \hfill
    \begin{minipage}[b]{0.48\textwidth}
        \centering
        \includegraphics[width=\textwidth]{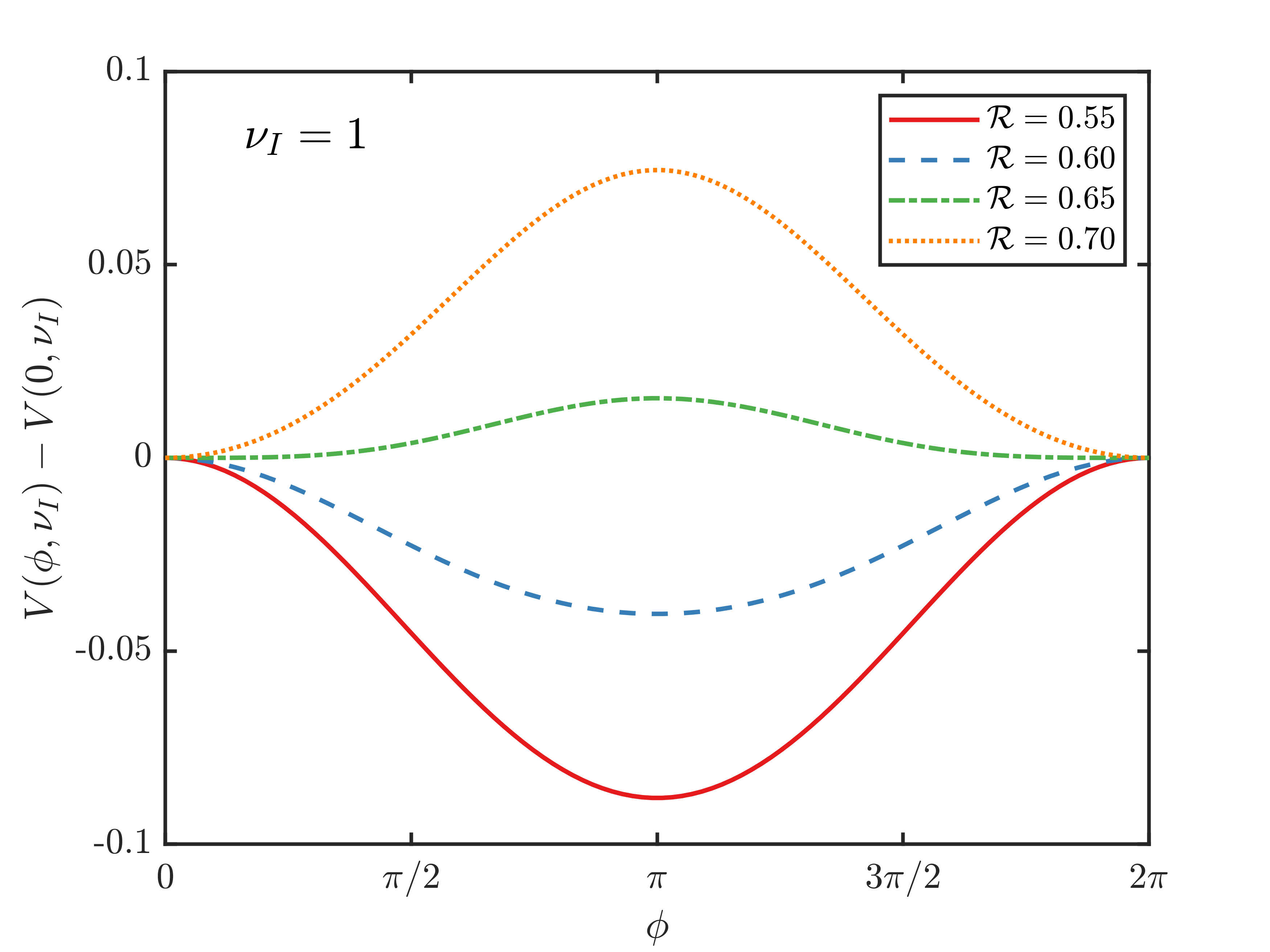}
    \end{minipage}
    \caption{Dimensionless one-loop Polyakov-loop potential for
    $\mathrm{SU}(2)$ on the rotation axis. Left: variation with
    $\nu_I=0,\,0.5,\,1$ at fixed $\mathcal R=0.55$. Right: variation
    with $\mathcal R=0.55,\,0.60,\,0.65,\,0.70$ at fixed
    $\nu_I=1$.}
    \label{fig1}
\end{figure}

We first discuss the $\mathrm{SU}(2)$ results. Figure~\ref{fig1} shows the
potential for several parameter choices. In the left panel, at fixed
$\mathcal R=0.55$, increasing imaginary rotation weakens the deconfined
minimum until the center-symmetric configuration becomes the global
minimum. A sufficiently small system thus retains strong enough
spin--rotation coupling for the one-loop potential to favor confinement.
In the right panel, we fix $\nu_I=1$ and compare
$\mathcal R=0.55,\,0.60,\,0.65,\,0.70$. Increasing $\mathcal R$
suppresses the spin-rotation phase
$\widetilde\Omega_I=\nu_I/\mathcal R$, and the confined configuration
rapidly loses its advantage. At $\mathcal R=0.65$, it is no longer the
global minimum.

\begin{figure}[htbp]
    \centering
    \includegraphics[width=0.65\textwidth]{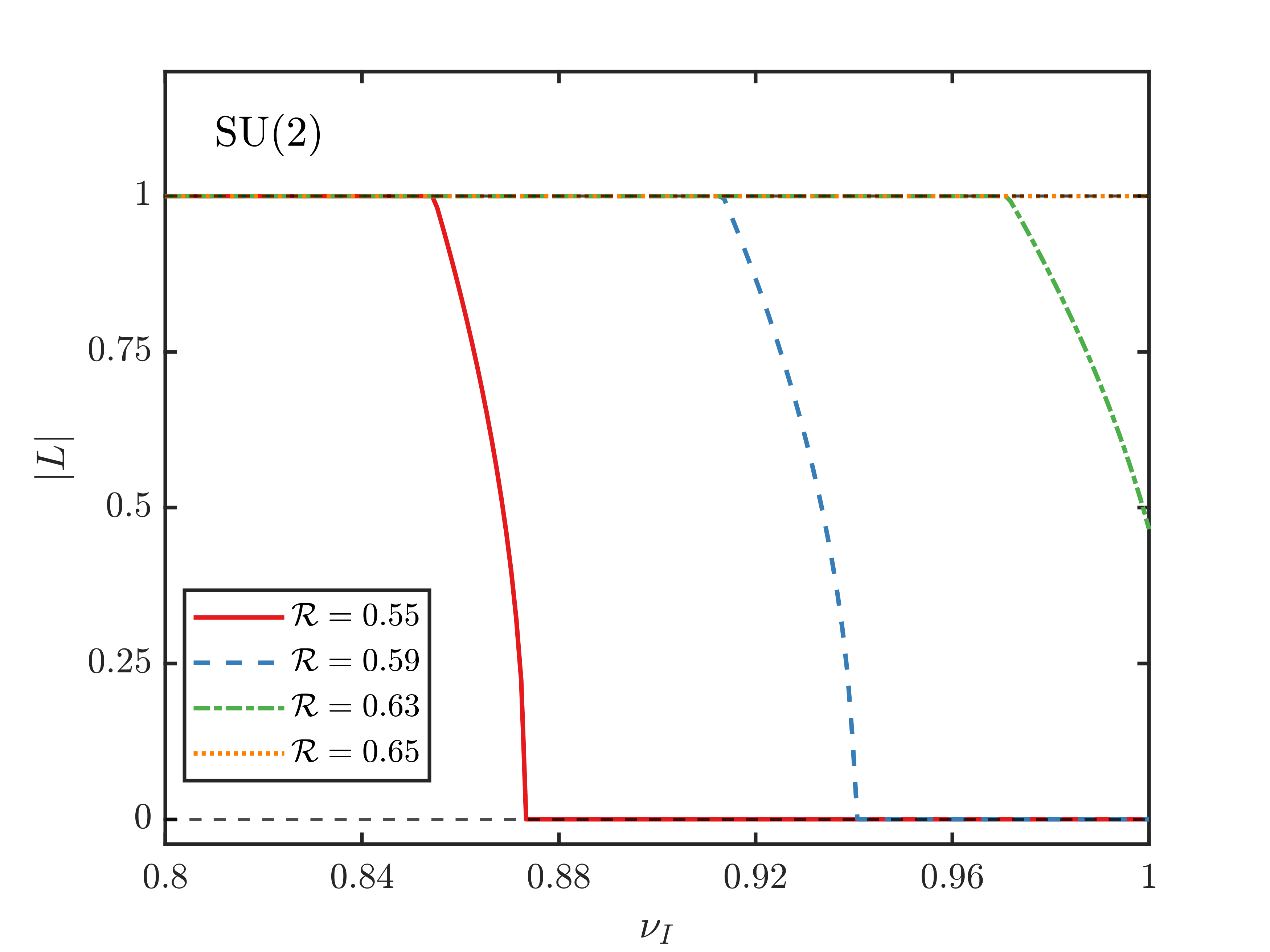}
    \caption{Modulus of the normalized fundamental Polyakov loop, $|L|$,
    versus $\nu_I$ for $\mathcal R=0.55,\,0.59,\,0.63,\,0.65$, evaluated
    on the rotation axis.}
    \label{fig2}
\end{figure}

Figure~\ref{fig2} shows $|L|=|\cos(\phi_{\min}/2)|$, the modulus of the normalized
fundamental Polyakov loop at the global potential minimum, as a function
of $\nu_I$. For $\mathcal R=0.55$ and $0.59$, it decreases continuously
and vanishes at the respective critical values, indicating a second-order
center-symmetry restoration transition in the one-loop potential. This is
compatible with the second-order thermal deconfinement transition of pure
$\mathrm{SU}(2)$ \cite{Engels:1994xj}. At $\mathcal R=0.63$, $|L|$ approaches the confined
value but remains nonzero up to $\nu_I=1$; the minimum still breaks
center symmetry, and the system remains deconfined. At
$\mathcal R=0.65$, $|L|=1$ throughout the parameter range.

\begin{figure}[htbp]
    \centering
    \includegraphics[width=0.65\textwidth]{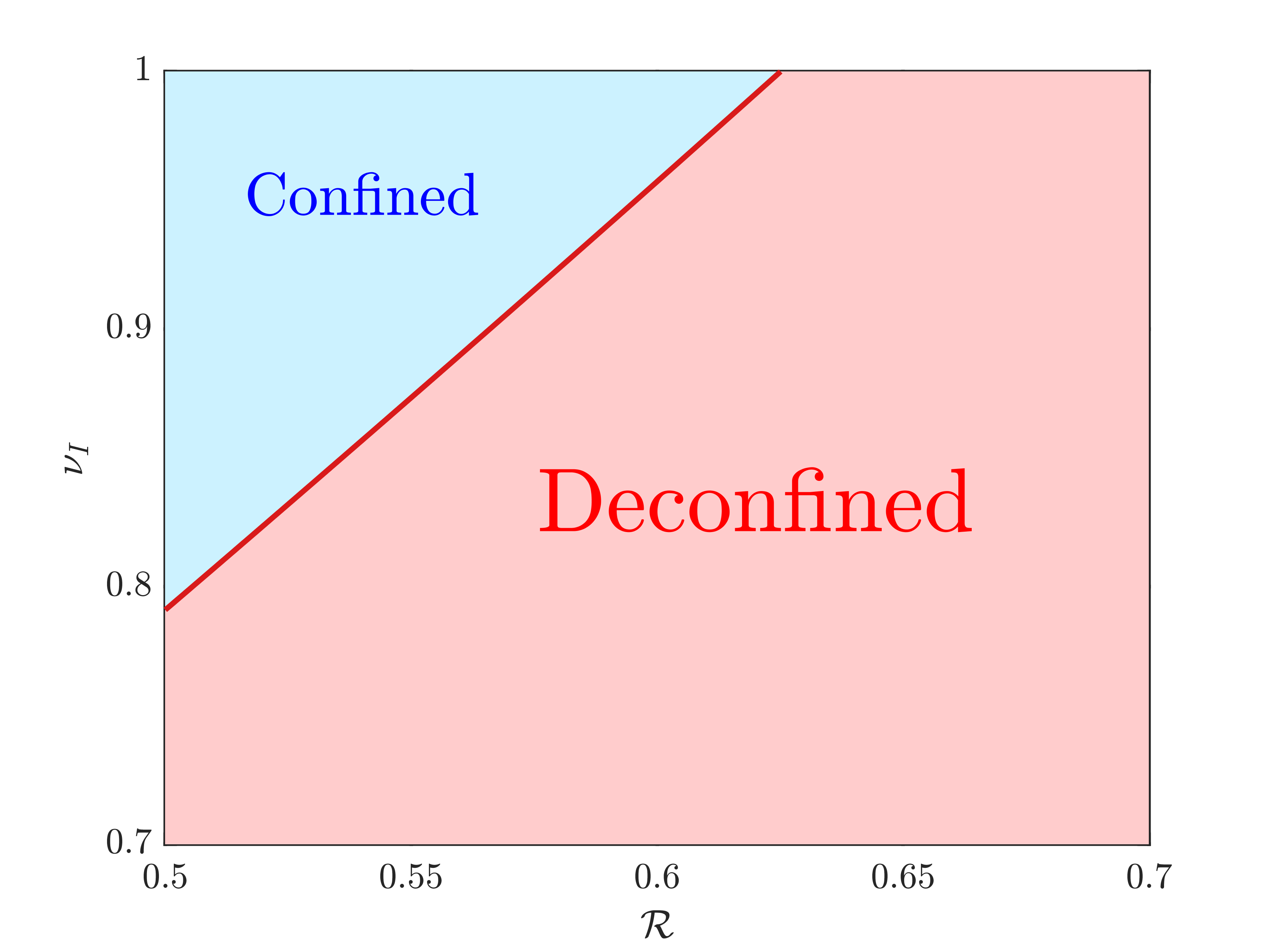}
    \caption{Phase diagram in the $\mathcal R$--$\nu_I$ plane obtained
    from the local one-loop $\mathrm{SU}(2)$ potential on the rotation
    axis.}
    \label{fig3}
\end{figure}

Figure~\ref{fig3} presents the phase diagram on the rotation axis. Numerically,
$\widetilde\Omega_I^{\rm crit}\simeq\pi/2$, so
$\nu_I^{\rm crit}$ grows nearly linearly with $\mathcal R$ and approaches
$1$ near $\mathcal R_{\rm axis}^{*\mathrm{SU}(2)}\simeq0.625$. This threshold lies
slightly below the analytic upper bound $2/\pi$, consistent with the
necessary condition $\widetilde\Omega_I\geq\pi/2$ for a confined minimum.
For $\mathcal R>\mathcal R_{\rm axis}^{*\mathrm{SU}(2)}$, no perturbative confinement
phase appears on the axis within the parameter range considered.

The numerical on-axis threshold $\mathcal R_{\rm axis}^*$ must be
distinguished from the analytic exclusion bound $\mathcal R\geq 2/\pi$,
which holds at every interior point $0\leq x<1$. Off-axis calculations
cannot alter this bound.

\begin{figure}[htbp]
    \centering
    \begin{minipage}[b]{0.32\textwidth}
        \centering
        \includegraphics[width=\linewidth]{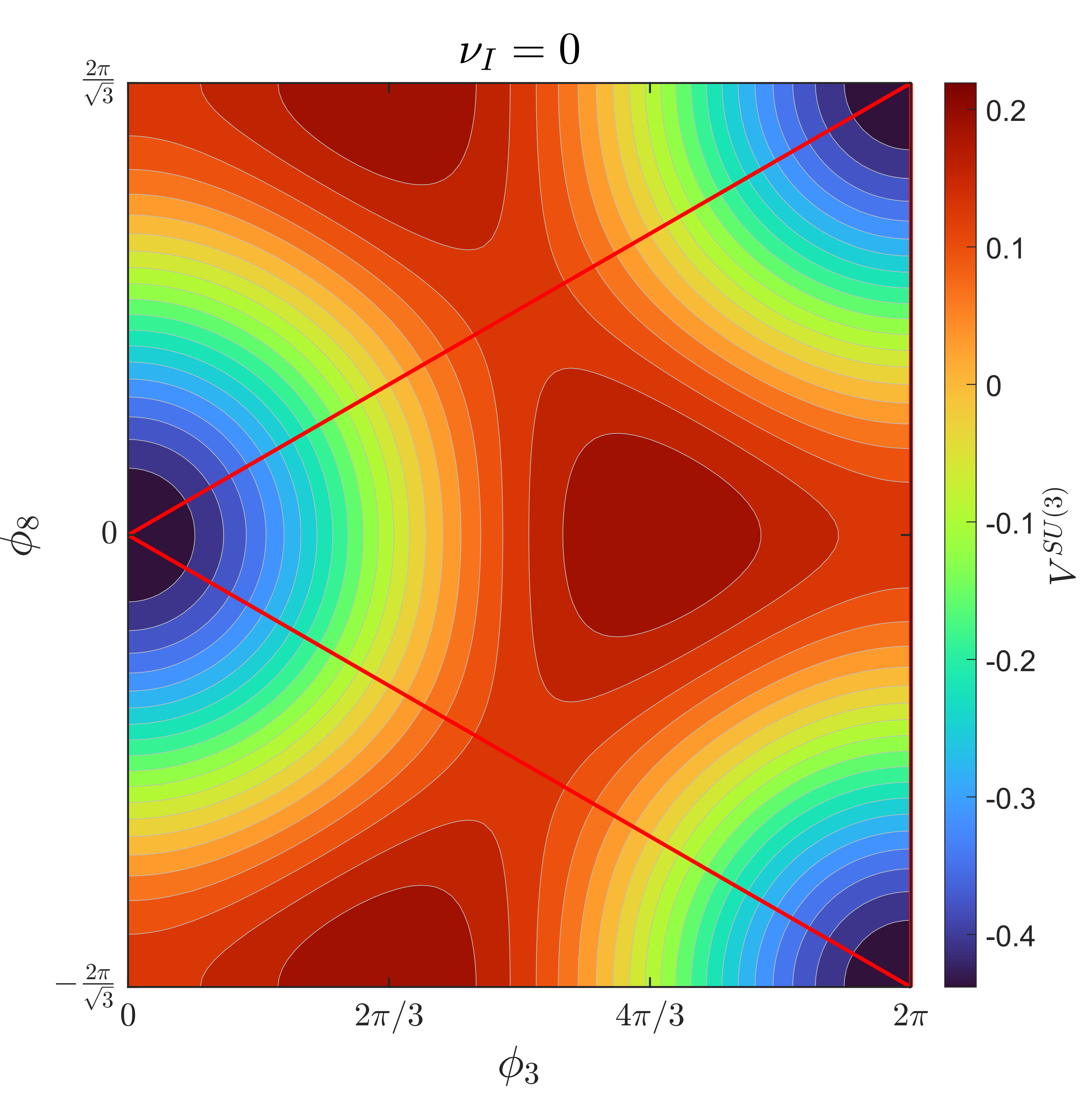}
    \end{minipage}
    \hfill
    \begin{minipage}[b]{0.32\textwidth}
        \centering
        \includegraphics[width=\linewidth]{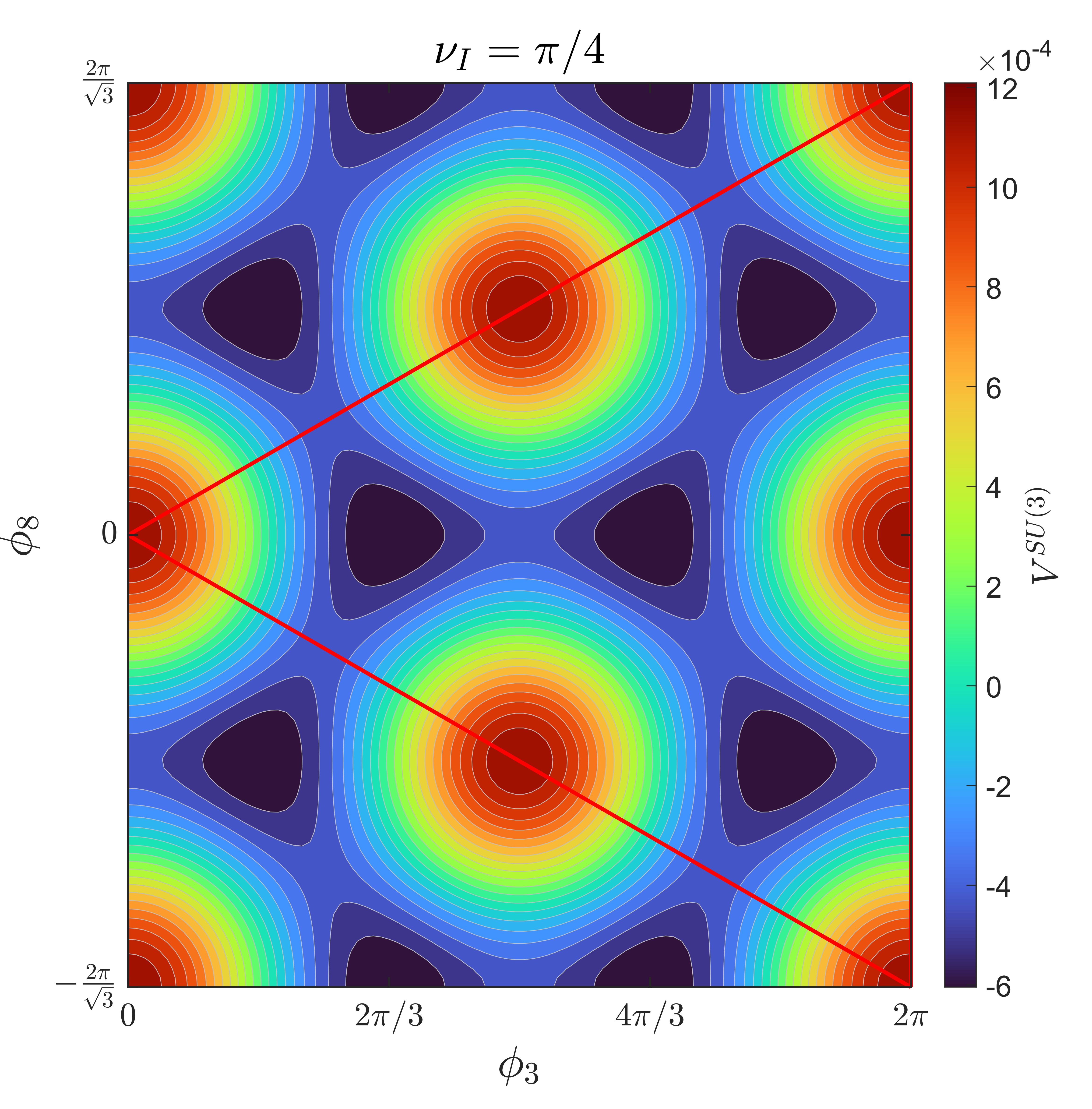}
    \end{minipage}
    \hfill
    \begin{minipage}[b]{0.32\textwidth}
        \centering
        \includegraphics[width=\linewidth]{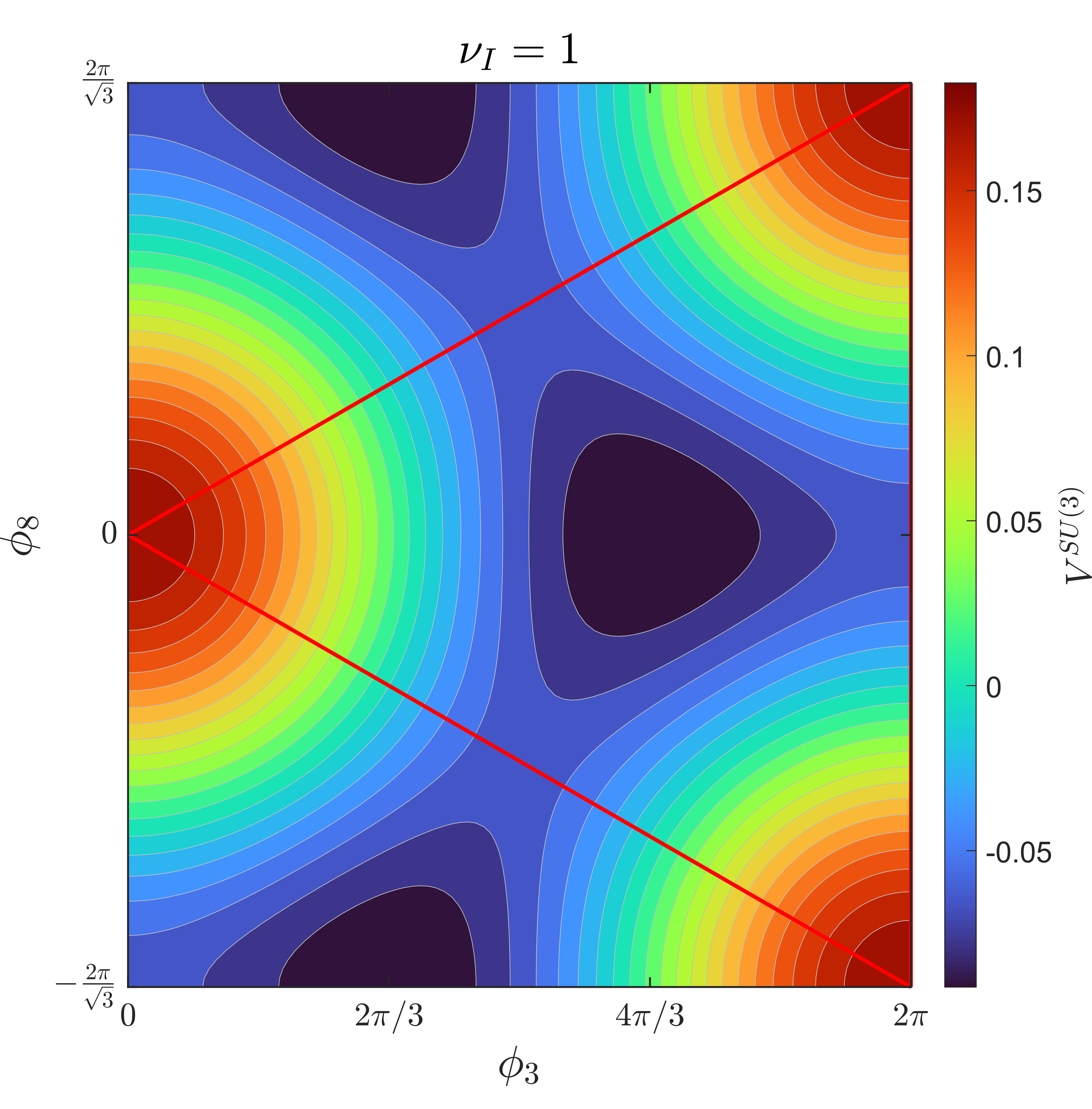}
    \end{minipage}
    \caption{Contour plots of the dimensionless one-loop Polyakov-loop
    potential for $\mathrm{SU}(3)$ on the rotation axis, at fixed
    $\mathcal R=0.5$ and $\nu_I=0,\,\pi/4,\,1$ (left to right). Warm (cool) colors indicate higher (lower) potential; see the color bar.}
    \label{fig4}
\end{figure}

\begin{figure}[t]
    \centering
    \includegraphics[width=0.65\textwidth]{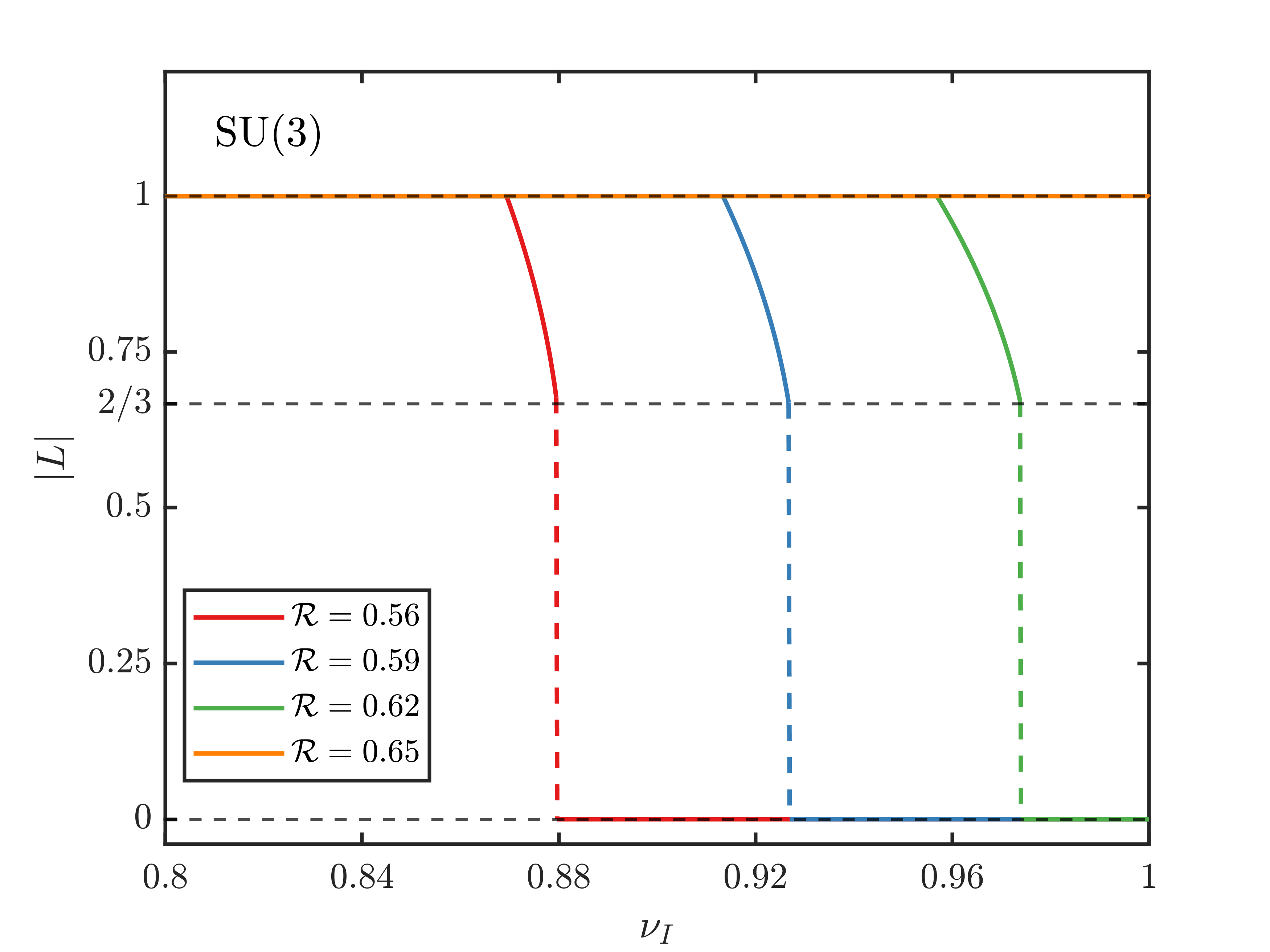}
    \caption{Modulus of the normalized fundamental Polyakov loop, $|L|$,
    versus $\nu_I$ for $\mathcal R=0.56,\,0.59,\,0.62,\,0.65$, evaluated
    on the rotation axis.}
    \label{fig5}
\end{figure}

The $\mathrm{SU}(3)$ results on the rotation axis likewise show that
increasing imaginary rotation can induce perturbative confinement. We
evaluate the potential over the triangular region in
$(\phi_3,\phi_8)$ spanned by the vertices $(0,0)$,
$(2\pi,2\pi/\sqrt{3})$, and $(2\pi,-2\pi/\sqrt{3})$. Figure~\ref{fig4} shows the
potential contours at fixed $\mathcal R=0.5$; Warm (cool) colors indicate higher (lower) potential; see the color bar.
For the values of $\mathcal R$ considered, numerical global minimization
is consistent with a first-order transition at $\widetilde\Omega_I^{\rm crit}=\pi/2$. The global minimum
jumps from the $B$ configuration,
$(\phi_3,\phi_8)=(2\pi/3,0)$, and its Weyl- and center-related configurations to 
the center-symmetric configuration $L_{\rm c}$. As
shown in Fig.~\ref{fig5}, $|L|$ jumps from $2/3$ to $0$ at the transition.
The second-order transition for $\mathrm{SU}(2)$ and the first-order transition
for $\mathrm{SU}(3)$ found here agree with the transition orders reported for
the unbounded system in Ref.~\cite{Chen:2022smf}.
Together with the constraint $|\nu_I|<1$, the numerical result gives the
on-axis threshold
$\mathcal R_{\rm axis}^{*\mathrm{SU}(3)}=2/\pi$; for
$\mathcal R>\mathcal R_{\rm axis}^{*\mathrm{SU}(3)}$, no perturbative
confinement phase appears within the range of $\nu_I$ considered.

Appendix~\ref{G} compares the potentials of $L_B$ and $L_{\rm c}$ on the
rotation axis and yields the necessary condition
$|\widetilde\Omega_I|\geq\pi/2$ for the center-symmetric configuration
to be a global minimum. The numerical results show a critical value of
$\pi/2$, although an analytic proof that it is exactly $\pi/2$ is beyond
the scope of this work.

\begin{figure}[htpb]
    \centering
    \includegraphics[
        width=0.7\textwidth
    ]{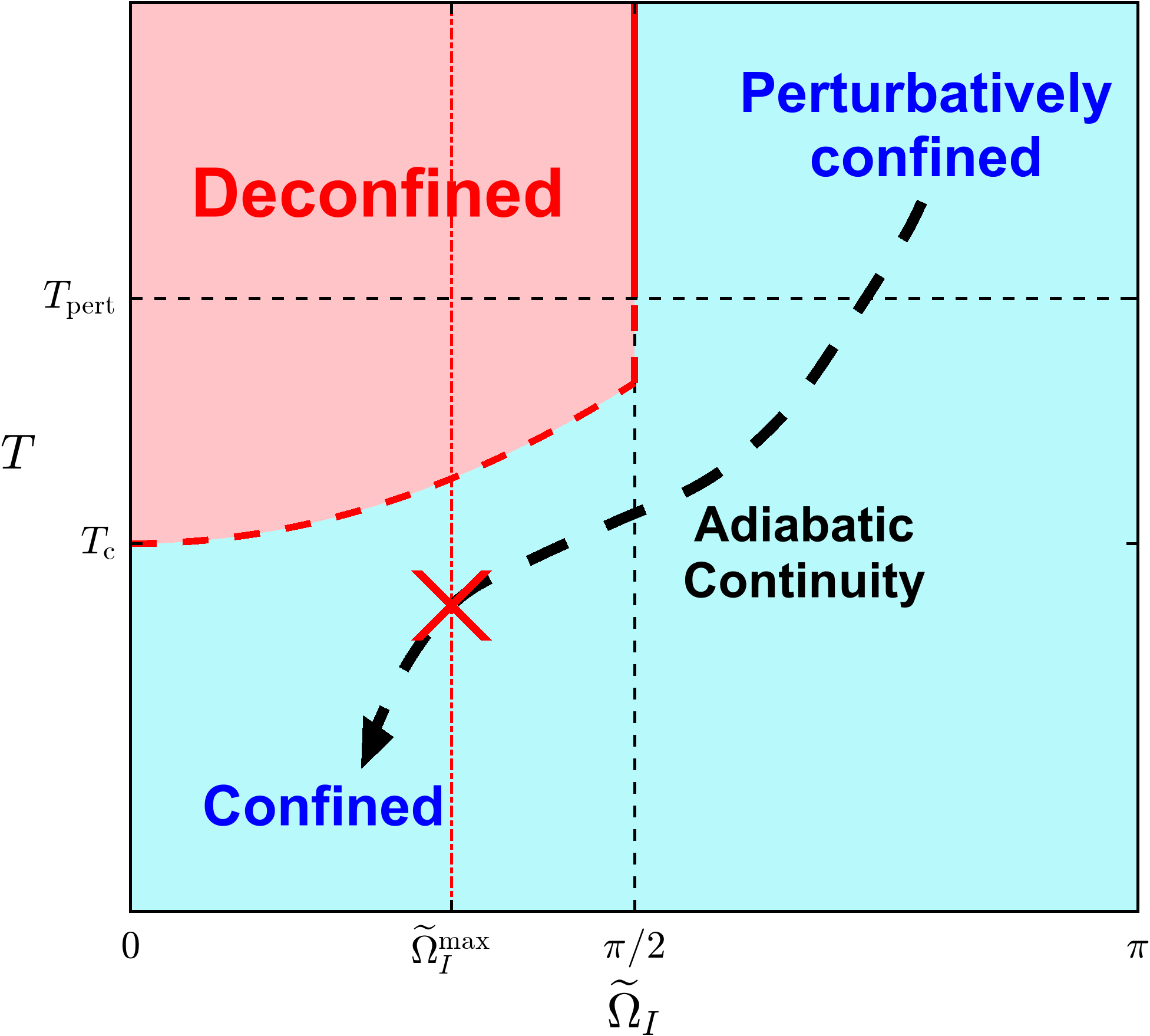}
    \caption{Phase diagram in the $\widetilde\Omega_I$--$T$ plane obtained from the local one-loop $\mathrm{SU}(3)$ potential on the rotation axis.}
    \label{fig6}
\end{figure}

Figure~\ref{fig6} sketches the phase diagram. The high-temperature perturbative boundary is based on the one-loop analysis, whereas the low-temperature confined region and the dashed adiabatic-continuity path follow the conjecture of Ref.~\cite{Chen:2022smf}. On the lattice, \(R=(N_s-1)a/2\) and \(T=1/(aN_t)\), so at fixed \(N_s\) and \(N_t\), varying \(a\) leaves \(\mathcal R=RT=(N_s-1)/(2N_t)\) unchanged. 
For any fixed
$\mathcal R>1$, the causality bound $|\nu_I|<1$ implies
$|\widetilde\Omega_I|<1$.
This range does not reach the perturbative-confinement region identified in our one-loop analysis. Thus, within the adopted parameter constraint, the proposed path is truncated before it reaches that region. The same parameter bound applies away from the rotation axis.

Under the homogeneous Dirichlet condition on the Bessel radial factor and
the rotational scaling constraints used here, a very small thermal radius
can retain sufficiently strong spin--rotation coupling for the one-loop
potential to favor a center-symmetric configuration. This perturbative
confinement phase requires a transverse radius smaller than the thermal
length, incompatible with the macroscopic thermal condition $\mathcal{R}\gg1$.
The mechanism therefore cannot induce perturbative confinement in a
parameter region satisfying both the macroscopic scale requirement and
the rotational constraint. It is worth noting that the heat-kernel exclusion theorem is a rigorous result within the adopted spectral prescription, while its generality under other physically admissible gauge-field boundary conditions remains to be investigated. 

If lattice calculations verify the adiabatic-continuity path between
conventional and perturbative confinement proposed in Ref.~\cite{Chen:2022smf} with freely
adjustable imaginary rotation, the imaginary angular velocity used would
very likely have to violate the causality bound. Results that violate
this bound, however, also lose their physically predictive power for real rotation through analytic continuation.

\section{Summary and outlook}
\label{sec:summary}

We have examined the relation between finite boundaries, rotational scaling constraints, and the continuous-spectrum description, and used it to reassess one-loop perturbative confinement under imaginary rotation. Starting from discrete scalar Bessel modes in a finite cylinder, we distinguished the summation spectrum in the completeness relation from the pure summation spectrum that counts modes in the operator trace, obtaining consistent local and global thermodynamic potentials. In the joint large-radius and slow-rotation limit, $R\to\infty$ and $\omega\to0$ at fixed $\nu=\omega R$, $|\nu|<1$, keeping $x=\rho/R<1$ fixed places the observation point far from the boundary while retaining a finite local rotational response. We derived the continuous mode-density measure $\zeta(\epsilon)$ analytically and verified that the spatial average of the local potential reproduces the global spectral sum. The usual local expression in an unbounded Bessel basis thus follows from the continuum limit of a bounded system, while its physical interpretation retains the scaling relation between angular velocity and system size.

Applying this framework to the one-loop Polyakov-loop effective potential of Yang--Mills theory, we identified the spin factor $\cos(n\widetilde\Omega_I)$ as a key ingredient for imaginary-rotation-induced perturbative confinement. Orbital rotation alone cannot produce the required change in vacuum structure. For $\omega=i\Omega_I$, the joint limit at fixed $\nu_I=\Omega_I R$ gives $\widetilde\Omega_I=\nu_I/\mathcal R\to0$. The fixed spin quantum number then makes spin-rotation coupling vanish, whereas orbital rotation survives as a positive, background-independent prefactor. It changes the curvature of the potential without changing the location of its minima, and cannot generate a center-symmetric minimum through the one-loop mechanism studied here.

Continuation under $\nu_I\to-i\nu$ reproduces direct real-rotation results for $|\nu|<1$. Real rotation increases the curvature around the deconfined minimum without moving it. Since a complete low-temperature nonperturbative confining branch is not included, this alone does not determine whether rotation raises or lowers the deconfinement critical temperature.

At finite size, spin-rotation coupling can remain substantial. Positivity of the disk Dirichlet heat kernel proves that $f_n$ is strictly positive in the interior. Finite size therefore preserves the respective roles of the spin and orbital contributions in selecting the vacuum, with spin rotation remaining the core mechanism of perturbative confinement. Angular comparison of the heat kernel yields the necessary conditions for a center-symmetric minimum in $\mathrm{SU}(2)$ and $\mathrm{SU}(3)$:
\[
\begin{aligned}
{\rm SU}(2):\quad&
|\widetilde\Omega_I|\geq\frac{\pi}{2},
&\qquad
\mathcal R\leq\frac{2|\nu_I|}{\pi}<\frac{2}{\pi},
\\
{\rm SU}(3):\quad&
|\widetilde\Omega_I|>\frac{\pi}{3},
&\qquad
\mathcal R<\frac{3|\nu_I|}{\pi}<\frac{3}{\pi},
\end{aligned}
\]
Under the adopted boundary conditions and rotational scaling constraints, one-loop perturbative confinement requires a transverse radius smaller than the thermal length, incompatible with the macroscopic thermal condition $\mathcal{R}\gg1$. The mechanism cannot induce perturbative confinement in a region satisfying both the macroscopic scale requirement and the rotational constraint.

If lattice calculations verify the adiabatic-continuity path between conventional and perturbative confinement proposed in Ref.~\cite{Chen:2022smf} with freely adjustable imaginary rotation, the imaginary angular velocity used would very likely have to violate the causality bound. Results that violate this bound, however, also lose their physically predictive power for real rotation through analytic continuation.

Future work can use the joint limit to study rotation analytically and reduce the numerical cost of direct finite-size calculations while retaining the boundary constraints and rotational response. This is particularly useful for loop calculations of rotation-dependent masses and coupling constants, which may be essential to bringing effective-model predictions into qualitative agreement with lattice results.

\begin{acknowledgments}
We acknowledge helpful discussions with Hao-Lei Chen. This work is supported in part by the National Natural Science  Foundation of China (NSFC) Grant Nos: 
12235016, 12221005, 12505148. 
\end{acknowledgments}

\appendix

\section{Analytic expression for the \texorpdfstring{$\zeta$}{zeta} measure}
\label{A}
For $j>\ell=|l|$, introduce an auxiliary angle $\theta$ through
\begin{equation}
j=\ell\sec\theta,\qquad 0<\theta<\frac{\pi}{2}.
\label{eq:bc-113}
\end{equation}
Then
\begin{equation}
\frac{\ell}{j}=\cos\theta.
\label{eq:bc-114}
\end{equation}

The large-order asymptotic formula for the Bessel function is
\begin{equation}
J_\ell(\ell\sec\theta)
\simeq
\sqrt{\frac{2}{\pi \ell\tan\theta}}\,
\cos\!\left[\ell(\tan\theta-\theta)-\frac{\pi}{4}\right].
\label{eq:bc-115}
\end{equation}

\textbf{At this order, the zeros are determined by the cosine phase; the prefactor does not determine their positions.}
Define
\begin{equation}
\Phi(\theta)=\ell(\tan\theta-\theta)-\frac{\pi}{4}.
\label{eq:bc-116}
\end{equation}
The zeros of $J_\ell(j)$ therefore approximately satisfy
\begin{equation}
\cos\Phi(\theta)=0
\label{eq:bc-117}
\end{equation}
Let $\theta_m$ and $\theta_{m+1}$ correspond to adjacent zeros:
\begin{equation}
j_{l,m}=\ell\sec\theta_m,\qquad
j_{l,m+1}=\ell\sec\theta_{m+1}.
\label{eq:bc-118}
\end{equation}
Their phases differ by approximately $\pi$:
\begin{equation}
\Phi(\theta_{m+1})-\Phi(\theta_m)\simeq\pi.
\label{eq:bc-119}
\end{equation}
At large $\ell$, $\Delta\theta_m\equiv\theta_{m+1}-\theta_m=O(\ell^{-1})$, allowing the derivative approximation

\begin{equation}
\Phi(\theta_{m+1})-\Phi(\theta_m)\simeq \frac{d\Phi}{d\theta}\Delta\theta_m.
\label{eq:bc-120}
\end{equation}
Differentiation gives
\begin{equation}
\frac{d\Phi}{d\theta}
=\ell(\sec^2\theta-1)
=\ell\tan^2\theta.
\label{eq:bc-121}
\end{equation}
Hence
\begin{equation}
\Delta\theta_m
\simeq\frac{\pi}{\ell\tan^2\theta_m}.
\label{eq:bc-122}
\end{equation}
Therefore
\begin{equation}
\begin{aligned}
\Delta j_{l,m}
&\simeq
\frac{dj}{d\theta}\bigg|_{\theta_m}\Delta\theta_m\\
&\simeq
\ell\sec\theta_m\tan\theta_m
\frac{\pi}{\ell\tan^2\theta_m}\\
&=\frac{\pi}{\sin\theta_m}.
\end{aligned}
\label{eq:bc-123}
\end{equation}
We thus obtain
\begin{equation}
\Delta j_{l,m}
\simeq
\frac{\pi}{
\sqrt{1-\left(\ell/j_{l,m}\right)^2}
}.
\label{eq:bc-124}
\end{equation}

\section{Large-order asymptotic form of \texorpdfstring{$N_{l,m}$}{N\_l,m}}
\label{B}
\begin{equation}
\ell\equiv |l|\to\infty,\qquad
\frac{\ell}{j_{l,m}}\to\epsilon\in(0,1)
\label{eq:bc-125}
\end{equation}
The exact finite-cylinder normalization is
\begin{equation}
N_{l,m}
=
\frac{R^2}{2}J_{l+1}^2(j_{l,m}).
\label{eq:bc-126}
\end{equation}
The recurrence relation
\begin{equation}
J_l'(u)=\frac{l}{u}J_l(u)-J_{l+1}(u),
\label{eq:bc-127}
\end{equation}
implies, at the zero $j=j_{l,m}$,
\begin{equation}
J_l(j)=0,\qquad
J_{l+1}(j)=-J_l'(j).
\label{eq:bc-128}
\end{equation}
Hence
\begin{equation}
N_{l,m}=\frac{R^2}{2}[J_l'(j)]^2.
\label{eq:bc-129}
\end{equation}
In the fixed-ratio oscillatory region $u>\ell$, the large-order asymptotic form is
\begin{equation}
J_\ell(u)\simeq A(u)\cos\Phi(u),
\label{eq:bc-130}
\end{equation}
with
\begin{equation}
A(u)=
\sqrt{\frac2\pi}(u^2-\ell^2)^{-1/4},
\label{eq:bc-131}
\end{equation}
\begin{equation}
\Phi(u)
=
\sqrt{u^2-\ell^2}
-\ell\arccos\frac \ell u
-\frac\pi4.
\label{eq:bc-132}
\end{equation}
The derivative of the phase is
\begin{equation}
\Phi'(u)=\sqrt{1-\frac{\ell^2}{u^2}}.
\label{eq:bc-133}
\end{equation}
This is the phase variation underlying the zero-spacing calculation in Eq.~\eqref{eq:bc-121}. Differentiating the asymptotic expression gives, to leading order,
\begin{equation}
J_\ell'(u)
\simeq
A'(u)\cos\Phi(u)
-
A(u)\Phi'(u)\sin\Phi(u).
\label{eq:bc-134}
\end{equation}

At a zero, the leading phase satisfies
\begin{equation}
\cos\Phi(j)\simeq0,
\qquad
\sin^2\Phi(j)\simeq1.
\label{eq:bc-135}
\end{equation}
Hence
\begin{equation}
{[J_\ell'(j)]^2}
\simeq A^2(j)[\Phi'(j)]^2.
\label{eq:bc-136}
\end{equation}

Substituting the amplitude and phase derivative gives
\begin{equation}
\begin{aligned}
{[J_\ell'(j)]^2}
&\simeq
\frac{2}{\pi\sqrt{j^2-\ell^2}}
\left(1-\frac{\ell^2}{j^2}\right)\\
&=
\frac{2}{\pi j}
\sqrt{1-\frac{\ell^2}{j^2}}.
\end{aligned}
\label{eq:bc-137}
\end{equation}
For negative integer order, $J_{-\ell}=(-1)^\ell J_\ell$, so the squared derivative is unchanged and the result applies to both signs of $l$. Differentiation here uses the differentiable asymptotic expansion in the oscillatory region. For ratios held in $(0,1)$, the relative error tends to zero.

Substituting into $N_{l,m}$ gives
\begin{equation}
\begin{aligned}
N_{l,m}
&\simeq
\frac{R^2}{\pi j}
\sqrt{1-\frac{l^2}{j^2}}.
\end{aligned}
\label{eq:bc-138}
\end{equation}
This proves Eq.~\eqref{eq:bc-052}.

\section{Calculation of \texorpdfstring{$V_{\rm loc}$}{V\_loc}}
\label{C}
Using the logarithmic expansion
\begin{equation}
\ln(1-z)=-\sum_{n=1}^\infty \frac{z^n}{n},
\qquad |z|<1,
\label{eq:bc-140}
\end{equation}
we obtain
\begin{equation}
V_{\rm loc}
=
-\frac{1}{4\pi^2}
\sum_{\alpha}\sum_{n=1}^\infty \frac{1}{n}
\sum_{l,s}
\cos\!\left[
n\left(\widetilde\Omega_I (l+s)+\phi_\alpha\right)
\right]
\int_0^\infty \tilde k_\perp \,\mathrm{d} \tilde k_\perp
\int_{-\infty}^{\infty}\mathrm{d} \tilde k_z\,
J_{l}\!\left(\tilde k_\perp \widetilde\rho\right)^{2}
e^{-n\tilde k}.
\label{eq:after-log}
\end{equation}
We first perform the $\tilde k_z$ integral using
\begin{equation}
\int_0^\infty \mathrm{d} \tilde k_z\,
e^{-n\sqrt{\tilde k_\perp^2+\tilde k_z^2}}
=
\tilde k_\perp K_1(n \tilde k_\perp),
\qquad n>0,
\label{eq:bc-141}
\end{equation}
Eq.~\eqref{eq:after-log} becomes
\begin{equation}
\begin{aligned}
V_{\rm loc}
={}&
-\frac{1}{2\pi^2}
\sum_{\alpha}\sum_{n=1}^\infty \frac{\sum_{s=\pm1}\cos(n\phi_\alpha-sn\widetilde\Omega_I)}{n}\\
&\times\sum_{l}
\cos\!\left(n\widetilde\Omega_I l\right)
\int_0^\infty \tilde k_\perp^2 \,\mathrm{d} \tilde k_\perp
\,
J_{l}\!\left(\tilde k_\perp \widetilde\rho\right)^{2}
K_1\!\left(n\tilde k_\perp \right).
\end{aligned}
\label{eq:after-kz}
\end{equation}
Next, Graf's addition formula,
\begin{equation}
\sum_{p\in\mathbb Z} e^{ip\theta}J_{p}\!\left(x\right)^{2}
=
J_{0}\!\left(2x\sin(\theta/2)\right),
\label{eq:bc-142}
\end{equation}
implies
\begin{equation}
\sum_{l\in\mathbb Z}
\cos\!\left(n\widetilde\Omega_I l\right)
J_l\!\left(\tilde k_\perp \widetilde\rho\right)^{2}
=
J_{0}\!\left(2\tilde k_\perp \widetilde\rho\sin(n\widetilde\Omega_I/2)\right).
\label{eq:l-sum}
\end{equation}
Substituting Eq.~\eqref{eq:l-sum} into Eq.~\eqref{eq:after-kz} gives
\begin{equation}
V_{\rm loc}
=
-\frac{1}{2\pi^2}
\sum_{\alpha}\sum_{s=\pm1}\sum_{n=1}^\infty \frac{\cos(n\phi_\alpha-sn\widetilde\Omega_I)}{n}
\int_0^\infty \tilde k_\perp^2 \,\mathrm{d} \tilde k_\perp
\,
J_{0}\!\left(2\tilde k_\perp \widetilde\rho\sin(n\widetilde\Omega_I/2)\right)
K_1\!\left(n\tilde k_\perp \right).
\label{eq:dimensionless}
\end{equation}
The integral identity
\begin{equation}
\int_0^\infty u^2 J_0(au)K_1(bu)\,\mathrm{d} u
=
\frac{2b}{(a^2+b^2)^2},
\qquad a\in \mathbb{R},\ b>0,
\label{eq:bc-143}
\end{equation}
then evaluates the $\tilde k_\perp$ integral in Eq.~\eqref{eq:dimensionless}, yielding Eq.~\eqref{eq:bc-075}.

\section{Calculation of the global potential}
\label{D}
The spin-rotation shift vanishes in the joint limit, but both transverse polarizations must still be counted. Expanding with Eq.~\eqref{eq:bc-140} and performing the axial momentum integral first gives
\begin{equation}
\begin{aligned}
V_{\rm glob}(\boldsymbol\phi,\nu_I)
={}&\frac{1}{2\pi^2}\sum_\alpha\sum_{s=\pm1}
\int_0^\infty \tilde k_\perp\,d\tilde k_\perp
\int_{-1}^1d\epsilon\,\zeta(\epsilon)
\int_{-\infty}^{\infty}d\tilde k_z\\
&\qquad\times\left[-\sum_{n=1}^\infty\frac{e^{-n\tilde k}}{n}
\cos\!\left(n[\phi_\alpha+\epsilon\tilde k_\perp\nu_I]\right)\right]\\
={}&-\frac{1}{2\pi^2}\sum_\alpha\sum_{s=\pm1}\sum_{n=1}^\infty\frac1n
\int_0^\infty \tilde k_\perp\,d\tilde k_\perp
\int_{-1}^1d\epsilon\,\zeta(\epsilon)\,
2\tilde k_\perp K_1(n\tilde k_\perp)\\
&\qquad\times\cos\!\left(n[\phi_\alpha+\epsilon\tilde k_\perp\nu_I]\right)\\
={}&-\frac{1}{\pi^2}\sum_\alpha\sum_{s=\pm1}\sum_{n=1}^\infty\frac1n
\int_0^\infty \tilde k_\perp^2\,d\tilde k_\perp
\int_{-1}^1d\epsilon\,\zeta(\epsilon)\,
K_1(n\tilde k_\perp)\\
&\qquad\times\cos\!\left(n[\phi_\alpha+\epsilon\tilde k_\perp\nu_I]\right).
\end{aligned}
\label{eq:global-log-kz}
\end{equation}
Here we used
\begin{equation}
\int_{-\infty}^{\infty}d\tilde k_z\,e^{-n\tilde k}
=2\tilde k_\perp K_1(n\tilde k_\perp).
\label{eq:bc-144}
\end{equation}
Since $\zeta(\epsilon)$ is even, the sine term vanishes upon integration over $[-1,1]$. Hence
\begin{equation}
V_{\rm glob}(\boldsymbol\phi,\nu_I)
=-\frac{1}{\pi^2}
\sum_\alpha\sum_{s=\pm1}\sum_{n=1}^\infty\frac{\cos(n\phi_\alpha)}{n}
\int_{-1}^1d\epsilon\,\zeta(\epsilon)
\int_0^\infty d\tilde k_\perp\,\tilde k_\perp^2K_1(n\tilde k_\perp)
\cos(n\epsilon\nu_I\tilde k_\perp).
\label{eq:global-even-measure}
\end{equation}
Setting $u=n\tilde k_\perp$ gives
\begin{equation}
V_{\rm glob}(\boldsymbol\phi,\nu_I)
=-\frac{A(\nu_I)}{\pi^2}
\sum_\alpha\sum_{s=\pm1}\sum_{n=1}^\infty
\frac{\cos(n\phi_\alpha)}{n^4}=A(\nu_I)V_0(\boldsymbol\phi),
\label{eq:global-factorized}
\end{equation}
where
\begin{equation}
A(\nu_I)=\int_0^\infty du\,u^2K_1(u)
\int_{-1}^1d\epsilon\,\zeta(\epsilon)\cos(\nu_Iu\epsilon).
\label{eq:global-A-definition}
\end{equation}
The factorization is explicit: \textbf{the dependence on the background phases $\phi_\alpha$ separates completely from the dependence on $\nu_I$.} This relies on the massless dispersion relation used in perturbative QCD.

Substituting the analytic form of $\zeta$ and interchanging the integrals gives
\begin{equation}
A(\nu_I)=\int_0^\infty du\,u^2K_1(u)
\int_{-1}^1\frac{d\epsilon}{\pi}\sqrt{1-\epsilon^2}\cos(\nu_Iu\epsilon).
\label{eq:bc-145}
\end{equation}
The Fourier transform of the semicircular weight is
\begin{equation}
\int_{-1}^1\frac{d\epsilon}{\pi}\sqrt{1-\epsilon^2}\cos(z\epsilon)
=\frac{J_1(z)}{z},
\label{eq:bc-146}
\end{equation}
with the right-hand side understood as its continuous value $1/2$ at $z=0$. It follows that
\begin{equation}
A(\nu_I)=\frac1{\nu_I}\int_0^\infty du\,uK_1(u)J_1(\nu_Iu).
\label{eq:bc-147}
\end{equation}
Finally, using
\begin{equation}
\int_0^\infty du\,uK_1(u)J_1(\nu_Iu)=\frac{\nu_I}{1+\nu_I^2},
\label{eq:bc-148}
\end{equation}
we obtain
\begin{equation}
A(\nu_I)=\frac1{1+\nu_I^2}.
\label{eq:global-A-result}
\end{equation}

\section{Dirichlet heat kernel on the disk and positivity of the orbital spectral coefficients}
\label{E}
Introduce dimensionless transverse Cartesian coordinates $\widetilde{\boldsymbol\rho}=T\boldsymbol\rho=(\widetilde\rho_x,\widetilde\rho_y)$, with radial coordinate $\widetilde\rho=T\rho=\mathcal R x$, and consider the disk
\begin{equation}
D_{\mathcal R}=\{\widetilde{\boldsymbol\rho}:|\widetilde{\boldsymbol\rho}|<\mathcal R\}.
\label{eq:bc-149}
\end{equation}
With a homogeneous Dirichlet boundary condition, the transverse operator
\begin{equation}
\hat L_D=-\nabla_{\widetilde{\boldsymbol\rho}}^2=-\left( \frac{\partial^2}{{\partial\widetilde\rho_x} ^2}+\frac{\partial^2}{{\partial\widetilde\rho_y} ^2}\right)
=-\left(
\frac{\partial^2}{\partial\widetilde\rho^2}
+\frac1{\widetilde\rho}\frac{\partial}{\partial\widetilde\rho}
+\frac1{\widetilde\rho^2}\frac{\partial^2}{\partial\theta^2}
\right)
\label{eq:bc-150}
\end{equation}
has eigenstates satisfying, with $\tilde k_{\perp,lm}=j_{l,m}/\mathcal R$,
\begin{equation}
\hat L_D|l,m\rangle
=
\tilde k_{\perp,lm}^2|l,m\rangle,
\qquad
\langle \widetilde{\boldsymbol\rho}|l,m\rangle
=
J_l(\tilde k_{\perp,lm}\widetilde\rho)e^{il\theta}.
\label{eq:bc-151}
\end{equation}
The corresponding orthogonality relation is
\begin{equation}
\langle l',m'|l,m\rangle
=
\pi\mathcal R^2J_{l+1}^2(j_{l,m})\,
\delta_{ll'}\delta_{mm'}.
\label{eq:bc-152}
\end{equation}
The summation measure therefore gives
\begin{equation}
\sum_{l,m}
\frac{|l,m\rangle\langle l,m|}
{\pi\mathcal R^2J_{l+1}^2(j_{l,m})}
=\hat 1.
\label{eq:bc-153}
\end{equation}
Define its Dirichlet heat kernel by
\begin{equation}
K_D(t;\widetilde{\boldsymbol\rho},\widetilde{\boldsymbol\rho}')
\equiv
\langle\widetilde{\boldsymbol\rho}|e^{-t\hat L_D}|\widetilde{\boldsymbol\rho}'\rangle,
\qquad t>0,
\label{eq:bc-154}
\end{equation}
Here $t$ is a dimensionless auxiliary heat-kernel parameter, distinct from Euclidean time $\tau$. Writing $\theta=\arg\widetilde{\boldsymbol\rho}$ and $\theta'=\arg\widetilde{\boldsymbol\rho}'$, with endpoint radii $\widetilde\rho$ and $\widetilde\rho'$, the completeness relation gives
\begin{equation}
K_D(t;\widetilde{\boldsymbol\rho},\widetilde{\boldsymbol\rho}')
={}
\frac1{\pi\mathcal R^2}
\sum_{l,m}
\frac{
J_l(\tilde k_{\perp,lm}\widetilde\rho)
J_l(\tilde k_{\perp,lm}\widetilde\rho')
}{
J_{l+1}^2(j_{l,m})
}
e^{-t \tilde k_{\perp,lm}^2}
e^{il(\theta-\theta')}.
\label{eq:bc-155}
\end{equation}
Choose two points at the same radius and angular separation $\vartheta$:
\begin{equation}
\widetilde{\boldsymbol\rho}=(\mathcal R x,0),
\qquad
\widetilde{\boldsymbol\rho}_\vartheta=(\mathcal R x\cos\vartheta,\mathcal R x\sin\vartheta).
\label{eq:bc-156}
\end{equation}
Symmetry between positive and negative angular-momentum modes makes the kernel real:
\begin{equation}
K_D(t;\widetilde{\boldsymbol\rho},\widetilde{\boldsymbol\rho}_\vartheta)
=
\frac1{\pi\mathcal R^2}
\sum_{l,m}
\frac{J_l^2(j_{l,m}x)}{J_{l+1}^2(j_{l,m})}
e^{-t \tilde k_{\perp,lm}^2}
\cos(l\vartheta).
\label{eq:bc-157}
\end{equation}
The orbital phase thus corresponds to an angular displacement between the heat-kernel endpoints. The modified Bessel function has the integral representation
\begin{equation}
K_1(z)
=
\frac z4\int_0^\infty\frac{du}{u^2}
\exp\!\left(-u-\frac{z^2}{4u}\right),
\qquad z>0.
\label{eq:bc-158}
\end{equation}
Setting $z=nb$ and $u=b^2t$ gives Eq.~\eqref{eq:bc-096}. Write the orbital spectral coefficient as
\begin{equation}
f_n
=
\sum_{l,m}
\frac{2J_l^2(j_{l,m}x)}
{\mathcal R^2J_{l+1}^2(j_{l,m})}
\tilde k_{\perp,lm}K_1(n\tilde k_{\perp,lm})
\cos(n\widetilde\Omega_I l),
\label{eq:bc-160}
\end{equation}
Substituting the integral representation gives
\begin{equation}
f_n
={}
\frac n4\int_0^\infty\frac{dt}{t^2}
e^{-n^2/(4t)}
\sum_{l,m}
\frac{2J_l^2(j_{l,m}x)}
{\mathcal R^2J_{l+1}^2(j_{l,m})}
e^{-t \tilde k_{\perp,lm}^2}
\cos(n\widetilde\Omega_I l).
\label{eq:bc-161}
\end{equation}
With
\begin{equation}
\vartheta=n\widetilde\Omega_I,
\label{eq:bc-162}
\end{equation}
comparison with the heat-kernel spectral expansion yields
\begin{equation}
f_n(x;\mathcal R,\widetilde\Omega_I)
=
\frac{\pi n}{2}
\int_0^\infty\frac{dt}{t^2}
e^{-n^2/(4t)}
K_D(t;\widetilde{\boldsymbol\rho},\widetilde{\boldsymbol\rho}_\vartheta).
\label{orbit-hotcore}
\end{equation}
Absolute convergence justifies interchanging the sum and integral. Bounding the absolute cosine by $1$ reduces the estimate to the corresponding integral of the diagonal heat kernel. The factor $e^{-n^2/(4t)}$ suppresses small $t$, while the positive lowest eigenvalue of the finite disk ensures decay at large $t$. This representation is therefore well defined for every $n>0$.

We can also derive the joint-limit form of $f_n$ directly from Eq.~\eqref{orbit-hotcore}. At fixed $n$, $x<1$, and $\nu_I$, take $\mathcal R\to\infty$ with $\widetilde\Omega_I=\nu_I/\mathcal R$. The distance between the two endpoints is
\begin{equation}
d_{\mathcal R}=2\mathcal R x\left|\sin\frac{n\widetilde\Omega_I}{2}\right|\longrightarrow n|\nu_I|x,
\end{equation}
while both endpoints recede from the boundary. Thus the disk Dirichlet heat kernel tends to the free heat kernel,
\begin{equation}
K_D(t;\widetilde{\boldsymbol\rho},\widetilde{\boldsymbol\rho}_{n\widetilde\Omega_I})
\longrightarrow
\frac{1}{4\pi t}\exp\!\left[-\frac{n^2\nu_I^2x^2}{4t}\right].
\end{equation}
Using the free-kernel bound to control the $t$-integral, Eq.~\eqref{orbit-hotcore} then gives
\begin{equation}
\begin{aligned}
f_n&\longrightarrow\frac n8\int_0^\infty\frac{dt}{t^3}
\exp\!\left[-\frac{n^2[1+(\nu_Ix)^2]}{4t}\right]\\
&=\frac{2}{n^3[1+(\nu_Ix)^2]^2},
\end{aligned}
\end{equation}
in agreement with Eq.~\eqref{eq:fn-joint-limit}.

The Dirichlet heat kernel satisfies the diffusion equation
\begin{equation}
(\partial_t-\nabla_{\widetilde{\boldsymbol\rho}}^2)
K_D(t;\widetilde{\boldsymbol\rho},\widetilde{\boldsymbol\rho}')=0,
\label{eq:bc-163}
\end{equation}
with the boundary condition
\begin{equation}
K_D(t;\widetilde{\boldsymbol\rho},\widetilde{\boldsymbol\rho}')=0,
\qquad
\widetilde{\boldsymbol\rho}\in\partial D_{\mathcal R},
\label{eq:bc-164}
\end{equation}
Its initial condition is a unit point source at $\widetilde{\boldsymbol\rho}'$. On a connected disk with zero boundary values, a nonnegative initial heat distribution remains nonnegative. The strong maximum principle further gives, for any two interior points and any $t>0$,
\begin{equation}
K_D(t;\widetilde{\boldsymbol\rho},\widetilde{\boldsymbol\rho}')>0.
\label{eq:bc-165}
\end{equation}
Strict positivity also follows from a positive lower bound for the Dirichlet heat kernel on a bounded domain \cite{lierl2014dirichletheatkernelinner}.

For $0\le x<1$, both rotation-related endpoints remain inside the disk. Combining this with the positive integration weight,
\begin{equation}
\frac{\pi n}{2t^2}e^{-n^2/(4t)}>0,
\label{eq:bc-166}
\end{equation}
proves Eq.~\eqref{eq:bc-097}. Although individual cosine factors in the mode expansion may be negative, the complete sum represents diffusion between rotation-related points, and its integral with a positive weight is strictly positive.

\section{Positivity of \texorpdfstring{$\Delta V_2$}{Delta V2} on the exclusion interval}
\label{F}
The proof requires neither monotonicity of $\Delta V_2$ in $\widetilde\Omega_I$ nor monotonicity of $f_n$ in $n$. Denote the disk by
\begin{equation}
D_{\mathcal R}=\{\mathbf y\in\mathbb R^2:|\mathbf y|<\mathcal R\},
\label{eq:bc-168}
\end{equation}
Fix $0\le x<1$ and $\mathcal R>0$, set $\widetilde\rho=\mathcal R x$, and choose the Cartesian endpoints
\begin{equation}
\widetilde{\boldsymbol\rho}=(\widetilde\rho,0),\qquad
\widetilde{\boldsymbol\rho}_\vartheta=(\widetilde\rho\cos\vartheta,\widetilde\rho\sin\vartheta).
\label{eq:bc-169}
\end{equation}
Using the heat-kernel representation in Appendix~\ref{E}, Eq.~\eqref{orbit-hotcore}, define
\begin{equation}
h_t(\vartheta)
\equiv K_D(t;\widetilde{\boldsymbol\rho},\widetilde{\boldsymbol\rho}_\vartheta),
\label{eq:dv2-angular-kernel}
\end{equation}
as well as
\begin{equation}
A_t(\widetilde\Omega_I)
\equiv
\sum_{\substack{n\ge1\\n\ {\rm odd}}}
e^{-n^2/(4t)}\cos(n\widetilde\Omega_I)\,h_t(n\widetilde\Omega_I).
\label{eq:dv2-weighted-odd-sum}
\end{equation}
This gives
\begin{equation}
\Delta V_2(x,\widetilde\Omega_I)
=\frac2\pi\int_0^\infty\frac{dt}{t^2}\,A_t(\widetilde\Omega_I).
\label{eq:dv2-heat-representation}
\end{equation}
It is sufficient to establish, for every $t>0$,
\begin{equation}
A_t(\widetilde\Omega_I)>0,
\qquad 0\le\widetilde\Omega_I<\frac{\pi}{2},
\label{eq:dv2-at-positivity-goal}
\end{equation}
The disk Dirichlet heat kernel is bounded above by the free heat kernel:
\begin{equation}
0<K_D(t;\mathbf a,\mathbf b)
\le
\frac1{4\pi t}
\exp\!\left[-\frac{|\mathbf a-\mathbf b|^2}{4t}\right]
\le\frac1{4\pi t}
\label{eq:bc-170}
\end{equation}
Here $\mathbf a$ and $\mathbf b$ are interior points. Consequently,
\begin{equation}
0<\frac{f_n}{n}
\le
\frac18\int_0^\infty t^{-3}e^{-n^2/(4t)}\,dt
=\frac2{n^4}.
\label{eq:dv2-coefficient-bound}
\end{equation}
The last integral follows by setting $u=n^2/(4t)$. Thus
\begin{equation}
\sum_{\substack{n\ge1\\n\ {\rm odd}}}
\frac{f_n}{n}|\cos(n\widetilde\Omega_I)|
\le
2\sum_{\substack{n\ge1\\n\ {\rm odd}}}\frac1{n^4}
<\infty,
\label{eq:bc-171}
\end{equation}
which justifies the required interchange of sum and integral in the heat-kernel representation.

We first prove that, for fixed $t>0$ and $0<x<1$,
\begin{equation}
h_t(\vartheta_1)>h_t(\vartheta_2),
\qquad
0\le\vartheta_1<\vartheta_2\le\pi.
\label{eq:dv2-angular-monotonicity}
\end{equation}
Choose a reflection diameter by defining
\begin{equation}
\gamma=\frac{\vartheta_1+\vartheta_2}{2},
\qquad
\delta=\frac{\vartheta_2-\vartheta_1}{2}.
\label{eq:bc-172}
\end{equation}
Then
\begin{equation}
0<\gamma<\pi,\qquad
0<\delta\le\frac{\pi}{2},
\qquad
\vartheta_1=\gamma-\delta,\quad
\vartheta_2=\gamma+\delta.
\label{eq:bc-173}
\end{equation}
Let $\sigma$ denote the reflection about the diameter at angle $\gamma$. Clearly
\begin{equation}
\sigma\widetilde{\boldsymbol\rho}_{\vartheta_1}
=\widetilde{\boldsymbol\rho}_{\vartheta_2}.
\label{eq:bc-174}
\end{equation}
Choose the half-disk on one side of this diameter,
\begin{equation}
D_+=\{\mathbf y\in D_{\mathcal R}:
\arg\mathbf y\in(\gamma-\pi,\gamma)\}.
\label{eq:bc-175}
\end{equation}
The source $\widetilde{\boldsymbol\rho}$ and endpoint $\widetilde{\boldsymbol\rho}_{\vartheta_1}$ both lie strictly inside $D_+$, since
\begin{equation}
\gamma-\pi<0<\gamma,
\qquad
\gamma-\pi<\vartheta_1<\gamma.
\label{eq:dv2-reflection-interior}
\end{equation}
For $\mathbf y\in D_+$, define
\begin{equation}
G(t;\widetilde{\boldsymbol\rho},\mathbf y)
=
K_D(t;\widetilde{\boldsymbol\rho},\mathbf y)
-
K_D(t;\widetilde{\boldsymbol\rho},\sigma\mathbf y).
\label{eq:dv2-antisymmetric-kernel}
\end{equation}
The function has the following properties:
\begin{itemize}
\item \textbf{Heat equation:} Since $\sigma$ is an orthogonal reflection, the Laplacian is invariant under $\mathbf y\mapsto\sigma\mathbf y$:
\begin{equation}
\nabla_{\mathbf y}^{2}
K_D(t;\widetilde{\boldsymbol\rho},\sigma\mathbf y)
=
\left.
\nabla_{\mathbf z}^{2}
K_D(t;\widetilde{\boldsymbol\rho},\mathbf z)
\right|_{\mathbf z=\sigma\mathbf y}.
\label{eq:dv2-reflection-invariance}
\end{equation}
Each term in $G$ therefore satisfies the heat equation in $D_+$, and hence
\begin{equation}
\left(\partial_t-\nabla_{\mathbf y}^{2}\right)
G(t;\widetilde{\boldsymbol\rho},\mathbf y)=0,
\qquad \mathbf y\in D_+,\quad t>0.
\label{eq:dv2-G-heat-equation}
\end{equation}
\item \textbf{Diameter boundary:} On the reflection diameter, $\sigma\mathbf y=\mathbf y$, and therefore $G=0$.
\item \textbf{Circular-arc boundary:} Reflection preserves the disk. Thus, if $\mathbf y$ lies on the circular arc, both $\mathbf y$ and $\sigma\mathbf y$ lie on $\partial D_{\mathcal R}$, where the disk Dirichlet heat kernel vanishes. Hence $G=0$ on the arc.
\item \textbf{Initial condition:} in $D_+$,
  \begin{equation}
G(0;\widetilde{\boldsymbol\rho},\mathbf y)
=
\delta(\mathbf y-\widetilde{\boldsymbol\rho}),
\qquad \mathbf y\in D_+.
\label{eq:bc-176}
\end{equation}
The reflected source $\sigma\widetilde{\boldsymbol\rho}$ lies in the opposite half-disk.
\end{itemize}

Uniqueness of the Dirichlet heat-equation solution gives
\begin{equation}
G(t;\widetilde{\boldsymbol\rho},\mathbf y)
=K_{D_+}(t;\widetilde{\boldsymbol\rho},\mathbf y).
\label{eq:dv2-semidisk-identity}
\end{equation}
Here $K_{D_+}$ obeys Dirichlet conditions \textbf{on both the diameter and the circular arc}.

Since $D_+$ is connected and both points lie in its interior, for every $t>0$
\begin{equation}
K_{D_+}(t;\widetilde{\boldsymbol\rho},\widetilde{\boldsymbol\rho}_{\vartheta_1})>0.
\label{eq:bc-177}
\end{equation}
Setting $\mathbf y=\widetilde{\boldsymbol\rho}_{\vartheta_1}$ in Eq.~\eqref{eq:dv2-semidisk-identity} gives
\begin{equation}
h_t(\vartheta_1)-h_t(\vartheta_2)
=K_{D_+}(t;\widetilde{\boldsymbol\rho},\widetilde{\boldsymbol\rho}_{\vartheta_1})>0.
\label{eq:bc-178}
\end{equation}
This proves Eq.~\eqref{eq:dv2-angular-monotonicity}.

On the axis, $x=0$, all endpoints $\widetilde{\boldsymbol\rho}_\vartheta$ coincide, and $h_t$ is angle independent. Hence $h_t$ is nonincreasing on $[0,\pi]$ for every $0\le x<1$.

\subsection*{An angular comparison with reference angle $\pi/2$}

Reflection symmetry and angular periodicity imply
\begin{equation}
h_t(-\vartheta)=h_t(\vartheta),
\qquad
h_t(\vartheta+2\pi)=h_t(\vartheta).
\label{eq:dv2-angular-symmetry}
\end{equation}
Define the common positive reference value
\begin{equation}
c_t\equiv h_t(\pi/2)
=K_D(t;\widetilde{\boldsymbol\rho},\widetilde{\boldsymbol\rho}_{\pi/2})>0.
\label{eq:dv2-positive-baseline}
\end{equation}
Every real angle $\vartheta$ can be reduced, using Eq.~\eqref{eq:dv2-angular-symmetry}, to $\bar\vartheta\in[0,\pi]$ such that
\begin{equation}
h_t(\vartheta)=h_t(\bar\vartheta),
\qquad
\cos\vartheta=\cos\bar\vartheta.
\label{eq:bc-179}
\end{equation}
By the monotonicity established above:
\begin{itemize}
\item if $\cos\vartheta\ge0$, then $\bar\vartheta\le\pi/2$, hence
  \begin{equation}
h_t(\vartheta)\ge c_t;
\label{eq:bc-180}
\end{equation}
\item if $\cos\vartheta\le0$, then $\bar\vartheta\ge\pi/2$, hence
  \begin{equation}
h_t(\vartheta)\le c_t.
\label{eq:bc-181}
\end{equation}
\end{itemize}
Therefore, for all real $\vartheta$,
\begin{equation}
\cos\vartheta\,[h_t(\vartheta)-c_t]\ge0.
\label{eq:dv2-cosine-comparison}
\end{equation}
This is the key comparison: the heat kernel is at least the reference value where the cosine is positive, and at most that value where the cosine is negative.
\textbf{The number of windings of $n\widetilde\Omega_I$ need not be tracked.} Equation~\eqref{eq:dv2-cosine-comparison} holds for every real angle, including each $\vartheta=n\widetilde\Omega_I$.

Applying Eq.~\eqref{eq:dv2-cosine-comparison} term by term to Eq.~\eqref{eq:dv2-weighted-odd-sum} gives
\begin{equation}
\begin{aligned}
A_t(\widetilde\Omega_I)
&=
c_t
\sum_{\substack{n\ge1\\n\ {\rm odd}}}
e^{-n^2/(4t)}\cos(n\widetilde\Omega_I)\\
&\quad+
\sum_{\substack{n\ge1\\n\ {\rm odd}}}
e^{-n^2/(4t)}\cos(n\widetilde\Omega_I)
[h_t(n\widetilde\Omega_I)-c_t]\\
&\ge c_tF_t(\widetilde\Omega_I),
\end{aligned}
\label{eq:dv2-at-lower-bound}
\end{equation}
where
\begin{equation}
F_t(\widetilde\Omega_I)
\equiv
\sum_{\substack{n\ge1\\n\ {\rm odd}}}
e^{-n^2/(4t)}\cos(n\widetilde\Omega_I).
\label{eq:dv2-odd-gaussian-sum}
\end{equation}
It remains to show that $F_t(\widetilde\Omega_I)>0$.

\subsection*{Positivity of the odd Gaussian-cosine sum}

Define the Jacobi theta function
\begin{equation}
\Theta_t(\vartheta)
\equiv
1+2\sum_{n=1}^{\infty}
e^{-n^2/(4t)}\cos(n\vartheta),
\qquad t>0.
\label{eq:dv2-theta-definition}
\end{equation}
It is even and $2\pi$-periodic. To establish its monotonicity, set
\begin{equation}
q=e^{-1/(4t)}\in(0,1).
\label{eq:dv2-theta-q}
\end{equation}
The Jacobi triple-product identity gives
\begin{equation}
\Theta_t(\vartheta)
=
\prod_{m=1}^{\infty}
(1-q^{2m})
\left(1+2q^{2m-1}\cos\vartheta+q^{4m-2}\right).
\label{eq:dv2-theta-product}
\end{equation}
Every factor is positive, since
\begin{equation}
1+2q^{2m-1}\cos\vartheta+q^{4m-2}
=
\left|1+q^{2m-1}e^{i\vartheta}\right|^2>0.
\end{equation}
Taking the logarithmic derivative of Eq.~\eqref{eq:dv2-theta-product}
yields
\begin{equation}
\frac{d}{d\vartheta}\log\Theta_t(\vartheta)
=
-2\sin\vartheta
\sum_{m=1}^{\infty}
\frac{q^{2m-1}}
{1+2q^{2m-1}\cos\vartheta+q^{4m-2}}.
\label{eq:dv2-theta-log-derivative}
\end{equation}
The series converges for every $t>0$. Thus
\begin{equation}
\frac{d}{d\vartheta}\Theta_t(\vartheta)<0,
\qquad 0<\vartheta<\pi,
\label{eq:dv2-theta-monotonicity}
\end{equation}
so $\Theta_t$ is strictly decreasing on $[0,\pi]$.

For the odd Gaussian-cosine sum $F_t(\widetilde\Omega_I)$, the identity
\begin{equation}
\cos\!\left[n(\pi-\widetilde\Omega_I)\right]
=(-1)^n\cos(n\widetilde\Omega_I)
\end{equation}
implies
\begin{equation}
F_t(\widetilde\Omega_I)
=
\frac14\left[
\Theta_t(\widetilde\Omega_I)
-\Theta_t(\pi-\widetilde\Omega_I)
\right].
\label{eq:dv2-odd-sum-theta}
\end{equation}
For $0\le\widetilde\Omega_I<\pi/2$, one has
\[
\widetilde\Omega_I<\pi-\widetilde\Omega_I\le\pi.
\]
The strict monotonicity of $\Theta_t$ therefore gives
\begin{equation}
F_t(\widetilde\Omega_I)>0,
\qquad
t>0,\quad
0\le\widetilde\Omega_I<\frac{\pi}{2}.
\label{eq:dv2-odd-sum-positive}
\end{equation}
At $\widetilde\Omega_I=\pi/2$, Eq.~\eqref{eq:dv2-odd-sum-theta}
gives $F_t(\pi/2)=0$.

This proves positivity of the \textbf{complete odd-cosine sum},
without requiring each individual cosine to be positive.

\subsection*{Combination: strict positivity of $\Delta V_2$}

Combining Eqs.~\eqref{eq:dv2-positive-baseline}, \eqref{eq:dv2-at-lower-bound} and \eqref{eq:dv2-odd-sum-positive}, for every $t>0$,
\begin{equation}
A_t(\widetilde\Omega_I)
\ge
c_tF_t(\widetilde\Omega_I)>0,
\qquad
0\le\widetilde\Omega_I<\frac{\pi}{2}.
\label{eq:dv2-at-positive}
\end{equation}
Substituting further into Eq.~\eqref{eq:dv2-heat-representation} yields the explicit positive lower bound
\begin{equation}
\Delta V_2(x,\widetilde\Omega_I)
\ge
\frac2\pi\int_0^\infty\frac{dt}{t^2}\,
c_tF_t(\widetilde\Omega_I)>0
\label{eq:bc-187}
\end{equation}
valid for
\begin{equation}
0\le x<1,\qquad
0\le\widetilde\Omega_I<\frac{\pi}{2}.
\label{eq:bc-188}
\end{equation}

Strict positivity follows because both interior heat kernels are positive for every $t>0$. The absolute-convergence estimate at the start of Appendix~\ref{F} ensures finiteness.

The argument also covers $x=0$. There $h_t$ is angle independent, so Eq.~\eqref{eq:dv2-at-lower-bound} is an equality, while $c_tF_t(\widetilde\Omega_I)$ remains strictly positive.

\subsection*{Endpoint and final conclusion}

At
\begin{equation}
\widetilde\Omega_I=\frac{\pi}{2}
\label{eq:bc-189}
\end{equation}
every odd $n$ satisfies
\begin{equation}
\cos(n\pi/2)=0.
\label{eq:bc-190}
\end{equation}
Hence Eq.~\eqref{eq:dv2-definition} directly gives
\begin{equation}
\Delta V_2(x,\pi/2)=0,
\qquad 0\le x<1.
\label{eq:dv2-endpoint-zero}
\end{equation}
In summary,
\begin{equation}
\Delta V_2(x,\widetilde\Omega_I)
\begin{cases}
>0,&0\le\widetilde\Omega_I<\pi/2,\\[2pt]
=0,&\widetilde\Omega_I=\pi/2,
\end{cases}
\qquad 0\le x<1.
\label{eq:dv2-sign-summary}
\end{equation}
Therefore, \textbf{for any interior position of the disk, $\Delta V_2$ is nonnegative on the whole closed interval $[0,\pi/2]$ and vanishes only at the right endpoint.}

Since $\Delta V_2$ is an even function of $\widetilde\Omega_I$, the same conclusion can be written as
\begin{equation}
\Delta V_2(x,\widetilde\Omega_I)>0\quad (|\widetilde\Omega_I|<\pi/2),
\qquad
\Delta V_2(x,\pm\pi/2)=0.
\label{eq:bc-191}
\end{equation}
The strict interior condition $x<1$ is essential. On the Dirichlet boundary, all local mode weights vanish, giving $\Delta V_2(1,\widetilde\Omega_I)=0$.

The proof uses the angular monotonicity of the disk heat kernel to compare the orbital factor with its reference value at $\pi/2$. The remaining odd Gaussian-cosine sum is then written as a difference of two values of $\Theta_t$; its positivity follows from the strict monotonicity of $\Theta_t$ on $[0,\pi]$.

\section{Heat-kernel exclusion bounds for center-symmetric backgrounds in
$\mathrm{SU}(3)$}
\label{G}
\subsection*{Exclusion bound from comparison with the deconfined configuration}

The comparison between the center-symmetric configuration $L_{\rm c}$ and the deconfined configuration $L_{\rm d}$ gives
\begin{equation}
\Delta V_3(x,\widetilde\Omega_I)
\equiv
V_{\rm loc}^{\mathrm{SU}(3)}(x,L_{\rm c};\widetilde\Omega_I)
-
V_{\rm loc}^{\mathrm{SU}(3)}(x,L_{\rm d};\widetilde\Omega_I)
=
\frac{9}{\pi^2}
\sum_{\substack{n\ge1\\3\nmid n}}
\frac{f_n}{n}\cos(n\widetilde\Omega_I).
\label{eq:su3-delta-V3}
\end{equation}
Using the disk heat-kernel representation, define
\begin{equation}
B_t(\widetilde\Omega_I)
\equiv
\sum_{\substack{n\ge1\\3\nmid n}}
e^{-n^2/(4t)}\cos(n\widetilde\Omega_I).
\label{eq:su3-Bt}
\end{equation}
The angular comparison established in Appendix~\ref{F},
\begin{equation}
\cos\vartheta\,
\bigl[h_t(\vartheta)-h_t(\pi/2)\bigr]\ge0,
\label{eq:su3-kernel-comparison}
\end{equation}
implies
\begin{equation}
\Delta V_3(x,\widetilde\Omega_I)
\ge
\frac{9}{2\pi}
\int_0^\infty \frac{dt}{t^2}\,
h_t(\pi/2)B_t(\widetilde\Omega_I).
\label{eq:su3-V3-lower-bound}
\end{equation}
We now show that $B_t(\widetilde\Omega_I)>0$ for $0\le\widetilde\Omega_I\le\pi/3$. Using the previously defined function $\Theta_t$ and its strict monotonicity on $[0,\pi]$, one obtains
\begin{equation}
B_t(\widetilde\Omega_I)
=
\frac13\left[
\Theta_t(\widetilde\Omega_I)
-\frac{
\Theta_t(2\pi/3-\widetilde\Omega_I)
+\Theta_t(2\pi/3+\widetilde\Omega_I)}{2}
\right].
\label{eq:su3-Bt-theta}
\end{equation}
Indeed, this identity follows by expanding the right-hand side in Fourier
modes: the coefficient of $\cos(n\widetilde\Omega_I)$ is
$\frac23[1-\cos(2n\pi/3)]$, which equals $1$ if $3\nmid n$ and vanishes
if $3\mid n$.

For $0\le\widetilde\Omega_I\le\pi/3$,
\begin{equation}
\widetilde\Omega_I
\le \frac{2\pi}{3}-\widetilde\Omega_I,
\qquad
\widetilde\Omega_I
<
\frac{2\pi}{3}+\widetilde\Omega_I
\le\pi.
\label{eq:su3-angle-ordering}
\end{equation}
Since $\Theta_t$ is strictly decreasing on $[0,\pi]$, the first comparison
in Eq.~\eqref{eq:su3-angle-ordering} gives a non-strict inequality, while
the second gives a strict inequality. Hence
\begin{equation}
B_t(\widetilde\Omega_I)>0,
\qquad
0\le\widetilde\Omega_I\le\frac{\pi}{3}.
\label{eq:su3-Bt-positive}
\end{equation}
It follows from Eq.~\eqref{eq:su3-V3-lower-bound} that
\begin{equation}
\Delta V_3(x,\widetilde\Omega_I)>0,
\qquad
0\le x<1,\quad
|\widetilde\Omega_I|\le\frac{\pi}{3}.
\label{eq:su3-general-exclusion}
\end{equation}
Thus, for the center-symmetric configuration to be a global minimum, a
necessary condition is
\begin{equation}
|\widetilde\Omega_I|>\frac{\pi}{3}.
\label{eq:su3-general-bound}
\end{equation}
The value $\pi/3$ is an exclusion bound, not the actual critical angular velocity.

\subsection*{A stronger exclusion bound on the rotation axis}

On the rotation axis, $x=0$, the two points entering the disk heat kernel
coincide for every angular separation. Consequently, the orbital heat-kernel
factor is independent of that separation:
\begin{equation}
h_t(\vartheta)=c_t,
\qquad
c_t\equiv h_t(0)>0.
\label{eq:su3-axis-kernel}
\end{equation}
Consider the two configurations
\begin{equation}
B:\quad(\phi_3,\phi_8)=\left(\frac{2\pi}{3},0\right),
\qquad
C:\quad(\phi_3,\phi_8)=\left(\frac{4\pi}{3},0\right),
\label{eq:su3-BC-configurations}
\end{equation}
where $C$ is center-symmetric, with $L_C=L_{\rm c}$. Their potential difference is
\begin{equation}
\begin{aligned}
\Delta V_{BC}(x,\widetilde\Omega_I)
&\equiv V_{\rm loc}^{\mathrm{SU}(3)}(x,L_B;\widetilde\Omega_I)-V_{\rm loc}^{\mathrm{SU}(3)}(x,L_C;\widetilde\Omega_I)\\
&=
\frac{8}{\pi^2}
\sum_{\substack{n\ge1\\n\ {\rm odd}}}
\frac{f_n(x;\mathcal R,\widetilde\Omega_I)}{n}
\cos(n\widetilde\Omega_I)\cos\frac{2n\pi}{3}.
\end{aligned}
\label{eq:su3-delta-VBC}
\end{equation}
At $x=0$, using the heat-kernel representation, this becomes
\begin{equation}
\Delta V_{BC}(0,\widetilde\Omega_I)
=
\frac{4}{\pi}
\int_0^\infty\frac{dt}{t^2}\,
c_t H_t(\widetilde\Omega_I),
\label{eq:su3-axis-VBC-heat}
\end{equation}
where
\begin{equation}
H_t(\widetilde\Omega_I)
\equiv
\sum_{\substack{n\ge1\\n\ {\rm odd}}}
e^{-n^2/(4t)}
\cos(n\widetilde\Omega_I)\cos\frac{2n\pi}{3}.
\label{eq:su3-axis-Ft}
\end{equation}
To determine the sign of $H_t$, use the odd-mode sum $F_t$ defined in Appendix~\ref{F}.
The previously defined $\Theta_t$ gives
\begin{equation}
F_t(\alpha)
=
\frac14\left[\Theta_t(\alpha)-\Theta_t(\pi-\alpha)\right].
\label{eq:su3-Gt-theta}
\end{equation}
It follows from the evenness and $2\pi$-periodicity of $\Theta_t$ that
$F_t$ is even and satisfies
\begin{equation}
F_t(\alpha+\pi)=-F_t(\alpha).
\label{eq:su3-Gt-antiperiod}
\end{equation}
Moreover, $F_t$ is strictly decreasing on $[0,\pi/2]$. Indeed, if $0\le a<b\le\pi/2$, then
\begin{equation}
4\bigl[F_t(a)-F_t(b)\bigr]
=
\Theta_t(a)-\Theta_t(b)+
\Theta_t(\pi-b)-\Theta_t(\pi-a)
>0,
\label{eq:su3-Gt-monotonicity}
\end{equation}
by the strict decrease of $\Theta_t$ on $[0,\pi]$.

The product-to-sum identity and Eq.~\eqref{eq:su3-Gt-antiperiod} yield
\begin{equation}
\begin{aligned}
H_t(\widetilde\Omega_I)
&=\frac12\left[
F_t\!\left(\widetilde\Omega_I+\frac{2\pi}{3}\right)
+
F_t\!\left(\widetilde\Omega_I-\frac{2\pi}{3}\right)
\right]\\
&=-\frac12\left[
F_t\!\left(\widetilde\Omega_I-\frac{\pi}{3}\right)
+
F_t\!\left(\widetilde\Omega_I+\frac{\pi}{3}\right)
\right].
\end{aligned}
\label{eq:su3-Ft-Gt}
\end{equation}
For $0\le\widetilde\Omega_I\le\pi/6$, both terms in the square brackets
are nonnegative and the first is strictly positive. For
$\pi/6<\widetilde\Omega_I<\pi/2$, evenness and anti-periodicity give
\begin{equation}
H_t(\widetilde\Omega_I)
=
-\frac12\left[
F_t\!\left(\left|\widetilde\Omega_I-\frac{\pi}{3}\right|\right)
-
F_t\!\left(\frac{2\pi}{3}-\widetilde\Omega_I\right)
\right].
\label{eq:su3-Ft-comparison}
\end{equation}
In this interval,
\[
0\le
\left|\widetilde\Omega_I-\frac{\pi}{3}\right|
<
\frac{2\pi}{3}-\widetilde\Omega_I
<\frac{\pi}{2}.
\]
The strict decrease of $F_t$ on $[0,\pi/2]$ therefore implies
\begin{equation}
H_t(\widetilde\Omega_I)<0,
\qquad
0\le\widetilde\Omega_I<\frac{\pi}{2}.
\label{eq:su3-Ft-negative}
\end{equation}
At $\widetilde\Omega_I=\pi/2$, every odd-order cosine vanishes, so
$H_t(\pi/2)=0$. By evenness, the corresponding statements hold for
negative $\widetilde\Omega_I$ as well.

Since $c_t>0$, Eq.~\eqref{eq:su3-axis-VBC-heat} gives
\begin{equation}
\Delta V_{BC}(0,\widetilde\Omega_I)<0,
\qquad
|\widetilde\Omega_I|<\frac{\pi}{2},
\label{eq:su3-axis-BC-exclusion}
\end{equation}
and
\begin{equation}
\Delta V_{BC}(0,\pm\pi/2)=0.
\label{eq:su3-axis-BC-degeneracy}
\end{equation}
Thus, on the rotation axis, the center-symmetric configuration $C$ cannot
be a global minimum for $|\widetilde\Omega_I|<\pi/2$. A necessary condition
for it to be a global minimum on the axis is therefore
\begin{equation}
|\widetilde\Omega_I|\ge\frac{\pi}{2}.
\label{eq:su3-axis-bound}
\end{equation}
This is an axis-specific exclusion bound; it does not establish that $C$
is the global minimum at or above $\pi/2$, nor does it extend the
$\pi/2$ bound to $x>0$.

\bibliographystyle{JHEP}
\bibliography{ref}

\end{document}